\documentclass[11pt,a4paper]{article}
\usepackage[margin=1in,headheight=14pt]{geometry}
\usepackage[T1]{fontenc}
\usepackage{lmodern,microtype,amsmath,amssymb,amsthm,mathtools}
\usepackage{thmtools,thm-restate}
\usepackage{graphicx,xcolor,tikz,enumitem,booktabs,needspace}
\usepackage{algorithm}
\usepackage[noend]{algpseudocode}
\usetikzlibrary{arrows.meta,positioning,calc,fit}
\definecolor{navy}{HTML}{143C63}
\definecolor{sea}{HTML}{006C65}
\definecolor{rust}{HTML}{AB4306}
\usepackage[hypertexnames=false,hidelinks,
 pdftitle={Prize-Collecting TSP below 3/2},
 pdfauthor={Morteza Alimi}]{hyperref}
\newif\ifquotas
\quotastrue
\declaretheorem[name=Theorem,numberwithin=section]{theorem}
\declaretheorem[name=Lemma,sibling=theorem]{lemma}
\declaretheorem[name=Corollary,sibling=theorem]{corollary}
\declaretheorem[name=Proposition,sibling=theorem]{proposition}
\declaretheorem[name=Remark,sibling=theorem,style=remark]{remark}
\newcommand{\Odd}{\operatorname{Odd}}
\newcommand{\OPT}{\operatorname{OPT}}

\setlist{leftmargin=1.65em,topsep=5pt,parsep=0pt,itemsep=3pt}
\allowdisplaybreaks[1]
\tikzset{
 dot/.style={circle,fill=navy,inner sep=1.8pt},
 point/.style={circle,draw=navy,fill=white,inner sep=1pt,minimum size=5.8mm},
 outline/.style={draw=sea,densely dashed,rounded corners=3pt,thick},
 treeedge/.style={draw=navy,line width=1.25pt,line cap=round},
 oldedge/.style={draw=rust,line width=1.2pt,dashed}}
\title{\bfseries Prize-Collecting TSP below $3/2$}
\author{Morteza Alimi\\[2pt]\normalsize University of Augsburg\quad\href{mailto:morteza.alimi@uni-a.de}{\texttt{morteza.alimi@uni-a.de}}}
\date{}
\begin{document}
\maketitle

\begin{abstract}
In the metric prize-collecting traveling salesman problem (PCTSP),
we minimize the length of a closed walk from a given depot plus the
penalties of the vertices it misses. With large penalties this is metric
TSP, for which the Christofides--Serdyukov algorithm achieves $3/2$
relative to the subtour relaxation. 
For PCTSP, Blauth, Klein and N\"agele obtained an LP-relative
approximation ratio of $1.599$. Li improved this to $1.55576$ through
a sharper analysis of a simplified version of their algorithm.
Both papers raised the question of whether $3/2$ is attainable.
We give a deterministic polynomial-time algorithm returning a solution of
cost at most $3/2$ times the optimum of the natural cut relaxation. 
It admits a combinatorial implementation and does not require solving the PCTSP
relaxation.

We build a tree by primal--dual growth with budgets proportional to
penalties. We correct parity with a join that can take detours to save
penalties. A second growth assigns discounts to a laminar family of
sets outside the tree. The join earns each discount on its first
passage through the set. We then attach a doubled forest to the tree
and the join. An integrality theorem for discounted joins lets us
compare the chosen join with a fractional one. In the analysis, copies
of tree edges supplement half the LP vector on deficient odd cuts.
We bound their cost together with that of the tree.

Combined with threshold rounding, the analysis turns every
$(3/2-\varepsilon)$-approximation for metric TSP relative to the subtour
relaxation into a $(3/2-\varepsilon^3/16)$-approximation for PCTSP
relative to the cut relaxation. We have verified the $3/2$-approximation
and this reduction in Lean~4. By the theorem of Karlin, Klein and
Oveis Gharan, both PCTSP and the prize-collecting rural postman problem
thus have approximation ratios and integrality gaps strictly below $3/2$.
\end{abstract}

\section{Introduction}\label{sec:intro}

In the \emph{prize-collecting traveling salesman problem} (PCTSP) we
are given a complete undirected graph with metric edge lengths, a depot
$r$ and a nonnegative penalty $\pi_v$ at every vertex $v$. We seek a
closed walk from $r$ that minimizes its length plus the penalties of the
vertices that it does not visit. Balas~\cite{balas} introduced a more
general problem with a minimum prize requirement. We study the case
without this requirement, as in Bienstock et al.~\cite{bgsw}.
Penalties larger than the length of an optimal tour force every vertex
to be visited, so PCTSP contains the metric traveling salesman
problem (TSP). Algorithms for PCTSP also apply to other routing problems.
Li~\cite[Theorem~1.1]{stroll} showed that an approximation ratio
$\alpha$ for PCTSP yields the ratio $\alpha+\kappa$, for every
fixed $\kappa>0$, for routing problems with optional visits and a fixed
number of prescribed vertices, such as prize-collecting stroll, in which
the walk runs between two given vertices~\cite[Corollary~1.1]{stroll}.

For metric TSP, the algorithm of Christofides and
Serdyukov~\cite{christofides,serdyukov} connects the vertices by a
minimum spanning tree and then makes all degrees even by adding a
minimum-length perfect matching on the vertices of odd degree. An
optimal solution of the subtour relaxation pays for the tree, and half
of it is a fractional solution for the parity correction. Thus the
tour costs at most $3/2$ times the optimum of the
relaxation~\cite{wolsey,cunningham,sw}. Karlin, Klein and Oveis Gharan first
broke the $3/2$ barrier with a randomized algorithm~\cite{kko21},
then proved a bound below $3/2$ relative to the subtour
relaxation~\cite{kko22} and derandomized the algorithm~\cite{kko}.

For PCTSP, Bienstock, Goemans, Simchi-Levi and Williamson~\cite{bgsw}
obtained the ratio $5/2$ by visiting the vertices whose fractional
visit in their LP solution reaches a threshold. Goemans and
Williamson~\cite{gw} obtained the ratio $2$ by a
primal--dual algorithm. Later algorithms achieved $2-\delta$ for a
constant $\delta>0$~\cite{abhk} and $1.91457$~\cite{goemans}. Relative
to the linear programming relaxation, Blauth and N\"agele~\cite{bn}
obtained $1.774$, Blauth, Klein and N\"agele~\cite[Theorem~1]{bkn}
$1.599$, and Li~\cite[Theorem~1]{li} $1.55576$.

Li~\cite[Section~1]{li} analyzes the algorithm of Blauth, Klein and
N\"agele~\cite{bkn} without its preliminary splitting-off step.
Both versions solve the PCTSP relaxation and decompose a fractional
solution into trees containing the depot. They prune each tree, pay
the penalties of vertices outside it and pair its odd-degree vertices
by a minimum-length perfect matching.

A fractional parity correction must put at least one unit across
each cut crossed by an odd number of tree edges. Half the LP edge
vector may supply much less if all vertices on the side away from the
depot have small fractional visits. Blauth, Klein and
N\"agele~\cite[Section~2, equation~(2)]{bkn} therefore supplement a
multiple of the LP edge vector with weighted copies of edges of the
pruned tree. Li~\cite[Section~3]{li} also uses auxiliary edges in the
analysis. For a given threshold on fractional visits, he prunes the
tree further and joins each remaining odd-degree vertex below the
threshold to a nearest vertex at or above it.

Blauth, Klein and N\"agele~\cite[Section~1]{bkn}
note that it is open whether PCTSP admits an efficient algorithm with
ratio $3/2$, which would match Christofides and Serdyukov, and
Li~\cite[Section~5]{li} asks whether PCTSP admits a $3/2$-approximation
relative to the relaxation.

We answer both questions. Our algorithm builds a single tree $B$ by
primal--dual growth with vertex budgets proportional to penalties.
It returns a walk of cost at most $3/2$ times the value of every
feasible LP solution (Theorem~\ref{thm:main}).

Consider a cut crossed an odd number of times by $B$. If the largest
fractional visit on the side away from the depot is $h$, half the LP
vector supplies at least $h$ units across the cut. In the analysis
we draw a uniform threshold in $(0,1]$ and use the merger order
from the growth process to select tree edges to copy. These copies
make every tree vertex below the threshold even. Whenever the threshold
exceeds $h$, all tree vertices on that side become even, so at least
one copy must cross the cut. The expected number of copies across
the cut is therefore at least $1-h$. Adding the average of the
copies to half the LP vector covers every such cut. We bound the
length of the copies together with that of $B$. To make any
prescribed set of nondepot tree vertices even, it suffices to add
twice the total budget of that set to the bound on the tree
(Lemma~\ref{lem:partial}).

\begin{figure}[t]
\centering
\begin{tikzpicture}[x=1cm,y=1cm,every node/.style={font=\small}]
 \foreach \i in {0,1}{
 \begin{scope}[xshift=\i*7.35cm]
 \foreach \j in {0,...,9}
   \coordinate (v\j) at ({180-36*\j}:2.34cm and 1.14cm);
 \draw[gray!65] (v5)--(v6)--(v7)--(v8)--(v9)--(v0);
 \draw[treeedge] (v0)--(v1)--(v2)--(v3)--(v4)--(v5);
 \ifnum\i=0
  \draw[oldedge] (v0)--(v5);
  \node at (0,.31) {chord: $91$};
  \node at (0,-1.92) {$95+91+4\cdot25=286$};
 \else
  \draw[draw=sea,line width=1.6pt] (v5)--(v6)--(v7)--(v8)--(v9)--(v0);
  \node at (0,-.35) {lower path: $95$};
  \node at (0,-1.92) {$95+95=190$};
 \fi
 \foreach \j in {0,...,9}{
   \ifnum\j<6 \def\vertexcolor{navy}\else\def\vertexcolor{sea}\fi
   \node[dot,fill=\vertexcolor] at (v\j){};
   \node at ({180-36*\j}:2.69cm and 1.48cm) {$\j$};
 }
 \end{scope}}
\end{tikzpicture}
\caption{An instance on the vertices $0,\dots,9$ with depot $r=0$,
lengths $c_{ij}=18\min\{|i-j|,10-|i-j|\}+1$ for $i\ne j$, and penalties
$\pi_i=39$ for $1\le i\le5$ and $\pi_i=25$ for $6\le i\le9$.
Only the relevant edges are drawn. The tree is the upper path
$0,1,\dots,5$, of length $95$, with odd-degree vertices $0$ and $5$.
On the left, the shortest parity correction uses the chord $\{0,5\}$,
of length $91$, leaving $100$ in penalties for vertices $6,\dots,9$.
On the right, the lower path of length $95$ visits all four vertices,
giving a walk of cost $190$. The walk on the left thus costs
$286>\tfrac32\cdot190$. Section~\ref{sec:example} shows that our
algorithm builds this tree and chooses the lower path, and that
$190$ is optimal even for the relaxation.}
\label{fig:detour}
\end{figure}
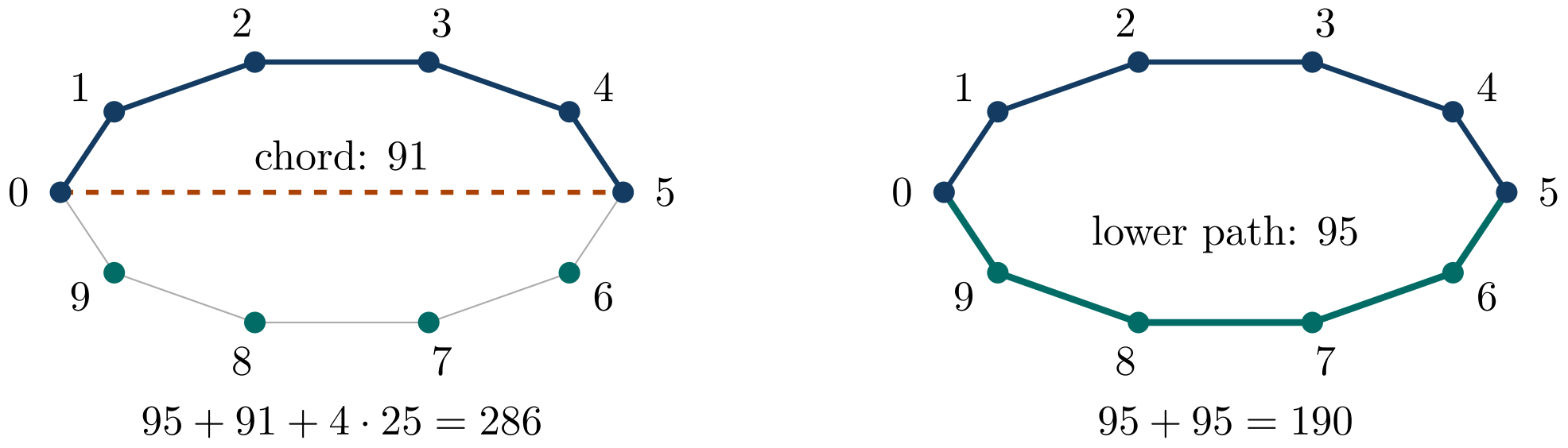

The copies serve only in the analysis. The walk consists of $B$, a
parity correction $J$ and two copies of an additional forest $F$.
A detour in $J$ can save the penalties of vertices along it and give
$F$ new places to attach. For the tree our algorithm builds in
Figure~\ref{fig:detour}, the shortest parity correction yields a walk
of cost more than $3/2$ times the optimum. A correction four units
longer saves one hundred units of penalties. We therefore give $J$
discounts for passing through certain sets outside the tree.
Our integrality theorem for discounted joins (Theorem~\ref{thm:pricing})
shows that the best parity correction costs no more after discounts
than the fractional one above.

\subsection{The relaxation and the main result}\label{sec:model}

We work in a finite connected undirected graph $G=(V,E)$ with lengths
$c_e\ge0$; parallel edges are allowed, loops are not. A solution is a
closed walk from $r$, possibly the walk that stays at $r$, and every
traversal of an edge counts towards its length. The cost of a walk is
its length plus the penalties of the vertices that it does not visit.
In a metric, repeated visits can be shortcut without changing the set of
visited vertices, so the metric problem is the special case of a
complete graph with metric lengths. We set $\pi_r=0$ and assume that all
input numbers are rational and encoded in binary.
Unless stated otherwise, all algorithms are deterministic.

For $S\subseteq V$ let $\delta(S)$ be the set of edges with exactly one
end in $S$, and write $\delta(v)=\delta(\{v\})$. For $x\in\mathbb R^E$
and $F\subseteq E$ write $x(F)=\sum_{e\in F}x_e$ and $c(x)=\sum_{e\in E}c_ex_e$.
For an edge multiset $A$ write $c(A)$ for its total length and
$d_A(S)=|A\cap\delta(S)|$ for the \emph{degree} of $S$ in $A$,
both counted with multiplicity. Let $V(A)$ be the set of endpoints
of edges in $A$. We identify an edge multiset with its multiplicity
vector when convenient. For an edge vector $w$ write $d_w(S)=w(\delta(S))$.

The \emph{height} $y_v\in[0,1]$ describes the extent to which vertex
$v$ is visited. Write $y_{\max}(S)=\max_{v\in S}y_v$ and
$y_{\max}(\varnothing)=0$. We use the degree-free cut relaxation
\begin{equation}\label{eq:lp}
 \renewcommand{\arraystretch}{1.25}
 \begin{array}{@{}l@{\quad}l@{\qquad}l@{}}
 \min & L+P, & \text{where } L=c(x)\text{ and }
   P=\displaystyle\sum_{v\in V}(1-y_v)\pi_v,\\[2pt]
 \text{s.t.} & x(\delta(S))\ge 2y_v & \text{for all } S\subseteq V\setminus\{r\}
   \text{ and } v\in S,\\
 & \multicolumn{2}{@{}l@{}}{x\ge0,\quad 0\le y\le1,\quad y_r=1.}
 \end{array}
\end{equation}
For $r\notin S$ the cut constraints say $x(\delta(S))\ge 2y_{\max}(S)$.
A closed walk from $r$ gives a feasible solution of the same cost
by letting $x_e$ count traversals of $e$ and $y_v$ indicate a visit
to $v$. For optimization we may cap each $x_e$ at two, since no
cut requires more and lengths are nonnegative. A minimum $v$--$r$ cut
for each $v\ne r$ suffices for separation, so~\eqref{eq:lp} can be
solved in polynomial time~\cite{gls}.

The LP relaxation of $P_1(j)$ in Bienstock et al.~\cite{bgsw}
already contains the rooted cuts of~\eqref{eq:lp} with $j=r$.
It also requires $x(\delta(v))=2y_v$ for every $v\in V$ and
$x_e\le1$ for every $e\in E$.
Goemans and Williamson~\cite[Section~4.3.2]{gw} give the degree-free
relaxation with a variable for each set of omitted vertices.
Replacing these variables by vertex heights gives~\eqref{eq:lp}.
The degree-constrained relaxation used in~\cite{bn,bkn,li} adds
$x(\delta(v))=2y_v$ for $v\ne r$ and $x(\delta(r))\le2$
to~\eqref{eq:lp}. These constraints preserve the optimum in a metric
(Remark~\ref{rem:degrees}). Our bounds need only the inclusion.

A ratio \emph{relative to} a relaxation bounds the cost of the returned
solution by a multiple of the optimum of the relaxation. The
\emph{integrality gap} is the infimum of all $\alpha\ge1$ such that
the optimal integral cost is at most $\alpha$ times the relaxation
optimum on every instance.

\begin{theorem}\label{thm:main}
There is a polynomial-time algorithm that, given $G$, $c$,
$\pi$ and $r$, returns a closed walk from $r$ whose cost is at most
$\tfrac32(L+P)$ for every feasible solution $(x,y)$
of~\eqref{eq:lp}.
\end{theorem}

Theorem~\ref{thm:main} compares one walk with all feasible solutions at
once, so the integrality gap of~\eqref{eq:lp}, and hence that of the
degree-constrained relaxation, is at most $3/2$. Only the analysis uses
$(x,y)$. For the parity correction we can solve a separate linear
program (Section~\ref{sec:priceproof}) or use ordinary minimum-length
joins and price updates (Appendix~\ref{sec:combjoin}). The latter makes
the entire $3/2$-approximation combinatorial. With the weight reduction
of Frank and Tardos~\cite{ft}, either implementation runs in strongly
polynomial time (Appendix~\ref{sec:strongpoly}).
The ratio is tight for this algorithm even on a single edge, where
the walk can cost $3/2$ times the common optimum of the problem
and~\eqref{eq:lp} (Section~\ref{sec:tight}).

Metric TSP transfers both hardness and integrality gaps to PCTSP.
Set each penalty outside the depot to more than four times the length
of a minimum spanning tree. Doubling the tree shows that every
$\alpha$-approximate walk with $\alpha<2$ visits all vertices and
hence yields an $\alpha$-approximate tour. In particular, PCTSP is
NP-hard to approximate within any factor below $123/122$~\cite{kls}.

For metric TSP on at least two vertices, the \emph{subtour relaxation}
requires $x\ge0$, $x(\delta(v))=2$ for every vertex $v$, and
$x(\delta(S))\ge2$ for every nonempty proper subset $S$ of the vertices.
The relaxation originates in the
subtour constraints of Dantzig, Fulkerson and Johnson~\cite{dfj} and
is also known as the Held--Karp relaxation~\cite{hk}. Every such $x$
is feasible for~\eqref{eq:lp} with all heights one. On the instances
with large penalties described above, the optimal walk and the optimal
tour cost the same. Hence the
integrality gap of~\eqref{eq:lp} is at least that of the subtour
relaxation, which is at least $4/3$ by the standard three-path
example (see, e.g.,~\cite[Proposition~2.24]{tvbook}).

The same reduction transfers any ratio $\alpha<3/2$ relative
to~\eqref{eq:lp} to metric TSP relative to the subtour relaxation.
Our second result transfers improvements in the opposite direction.

\begin{restatable}{theorem}{ThmStrict}\label{thm:strict}
Let $0<\varepsilon\le1/2$ be rational. Suppose that a polynomial-time
algorithm returns, for every instance of metric TSP, a tour of length
at most $3/2-\varepsilon$ times the optimum of the subtour relaxation.
Then there is a polynomial-time algorithm that, given $G$, $c$, $\pi$
and $r$, returns a closed walk from $r$ of cost at most
$3/2-\varepsilon^3/16$ times the optimum of~\eqref{eq:lp}.
\end{restatable}

We can assume $\varepsilon\le1/2$ since no ratio below one is
possible, and we may decrease $\varepsilon$ to a rational number.
The comparison with the subtour relaxation is essential here. We
use a solution of~\eqref{eq:lp} to bound the subtour optimum on
the vertices of large height
(Section~\ref{sec:strict}). Karlin, Klein and Oveis
Gharan~\cite[Theorem~1.1 of the full version]{kko} supply the hypothesis with
$\varepsilon=10^{-36}$, which gives the following unconditional
consequence.

\begin{corollary}\label{cor:unconditional}
There is a polynomial-time $(3/2-10^{-108}/16)$-approximation
for PCTSP relative to~\eqref{eq:lp}. The integrality gap of~\eqref{eq:lp},
and hence that of the degree-constrained relaxation in a metric, is at most
$3/2-10^{-108}/16$.
\end{corollary}

As a number, the saving $10^{-108}/16$ is negligible. Its significance
is qualitative: the integrality gap of the cut relaxation of PCTSP lies
strictly below $3/2$, and every improvement over $3/2$
for TSP relative to the subtour relaxation yields one for PCTSP, just as
every improvement for PCTSP relative to~\eqref{eq:lp} yields one for
TSP. Blauth, Klein and N\"agele~\cite[Section~1]{bkn} describe as an
ideal a transfer of every $\alpha$-approximation for TSP to PCTSP with
the same ratio or with an arbitrarily small loss.
Theorem~\ref{thm:strict} transfers LP-relative improvements below
$3/2$, but the saving is cubic in $\varepsilon$. To control the
penalties, our analysis gives weight $\varepsilon^2/4$ to a walk that
saves at least $\varepsilon L/4$ on length. Section~\ref{sec:overview-strict}
explains this trade-off.

\subsection{Further results}\label{sec:further}

The parity correction relies on an integrality theorem that may be of
independent interest (Theorem~\ref{thm:pricing}). Consider edge sets
whose odd-degree vertices are exactly a given set of terminals. Besides
their length, they pay a toll for every crossing of a set beyond the
second. The sets form a laminar family, so any two are disjoint or
nested. If each set avoids the terminals and is connected internally by
edges of length zero, the fractional and integral minima coincide.
In fact, the polyhedron that records capacities on edges outside a
forest of zero-length edges and allowances for extra crossings is
integral (Proposition~\ref{prop:capacities}). Given a rational fractional join, we
can also round it at no increase in cost. For $k$ sets this takes at
most $k+1$ ordinary minimum-length join computations
(Proposition~\ref{prop:round}). Appendix~\ref{sec:extras} gives a
min--max formula and shows why free interiors are needed.%
\ifquotas\ Appendix~\ref{sec:quota} allows some sets more than two
toll-free crossings.\fi

Appendix~\ref{sec:apps} extends Theorems~\ref{thm:main}
and~\ref{thm:strict} in two directions. First, a walk may also pay a
penalty for every edge that it does not traverse. With edge penalties
alone, this is the prize-collecting rural postman problem, for which
Li, Li, Li, Xie and Yang~\cite[Theorem~4.5]{rural} gave a ratio below
$1.6$. By subdividing edges we obtain the ratio $3/2+\kappa$ for every
fixed $\kappa>0$, and $3/2-\varepsilon^3/24$ under the hypothesis of
Theorem~\ref{thm:strict}, relative to the natural relaxation
(Theorem~\ref{thm:edge}). Second, the reduction of Li~\cite{stroll}
yields, under the same hypothesis, the ratio $3/2-\varepsilon^3/24$
relative to the optimum for prize-collecting routing problems with a
fixed number of prescribed vertices or pairs of endpoints, such as
prize-collecting stroll, multi-path TSP and ordered TSP
(Corollary~\ref{cor:routing}).

\paragraph{Organization.}
Section~\ref{sec:overview} gives the algorithm and derives
Theorem~\ref{thm:main} from the estimates in Section~\ref{sec:estimates}. After comparing related
techniques in Section~\ref{sec:related}, we prove a bound for a rooted
forest in Section~\ref{sec:growth}. We use it twice. In
Section~\ref{sec:first} we extend the bound to a tree together with
copies of some of its edges. In Section~\ref{sec:second} we apply
it to the forest attached to a join, using the integrality theorem
of Section~\ref{sec:price} to choose the join.
Section~\ref{sec:strict} proves Theorem~\ref{thm:strict}.
Section~\ref{sec:lean} describes the formal proof in Lean.

\section{Overview of the walk and the two estimates}\label{sec:overview}

The tree fixes only part of the walk. Write $K$ for its vertex set.
A parity correction may go outside $K$, and once we have chosen it,
any vertex along it can serve as an attachment point. Thus the
multigraph we traverse is
\[
  \underbrace{B}_{\text{tree on }K}
  \quad+\quad\underbrace{J}_{\text{parity correction}}
  \quad+\quad\underbrace{2F}_{\text{attachments, doubled}} .
\]
There are two difficulties in comparing this walk with the LP.
Inside $K$, an odd vertex of the tree may have height close to zero.
How can we afford to correct its parity? Outside $K$, a vertex may
have height close to one. How can we afford to leave it out?
The first estimate will make up the shortfall of $x/2$ on odd cuts.
The second will let the join use detours to reduce the cost of
visiting or omitting the remaining vertices.

\subsection{Joins and growth}

For an edge multiset $A$, let $\Odd(A)$ be its set of odd-degree
vertices. Since an internal edge contributes twice to the degree sum
over $S$, we have $d_A(S)\equiv |S\cap\Odd(A)|\pmod 2$.
For an even set $T\subseteq V$, a \emph{$T$-join} is a multiset of
edges $J$ with $\Odd(J)=T$. A cut $\delta(S)$ is \emph{$T$-odd} if
$|S\cap T|$ is odd. Both of its sides, or \emph{shores}, then contain
an odd number of vertices of $T$, and every $T$-join crosses it.
A \emph{fractional $T$-join} is a vector $z\ge0$ with $z(\delta(S))\ge1$
for every $T$-odd cut $\delta(S)$. Edmonds and Johnson~\cite{ej} proved
that, for nonnegative lengths, a minimum-length $T$-join is no longer
than any fractional $T$-join. In a metric, decompose a $T$-join into
cycles and trails pairing the vertices of $T$. Discarding the cycles
and shortcutting the trails gives a perfect matching on $T$ of no
greater length, as in the parity correction of Christofides and Serdyukov.

For PCTSP, shortcutting a join could lose visits. We therefore allow
the join to use the whole graph. To decide which detours are worth
taking, we use the same primal--dual method that builds the tree.

We use two variants of Goemans--Williamson growth~\cite{gw,abhk}.
In each run the \emph{base} $Q$ starts as one component, and each
$v\notin Q$ starts alone with a budget. A component disjoint from $Q$
is active while it has budget left. It spends one unit per unit of
time, pooling the remaining budgets when components merge. The base
component spends nothing and is either always active or never active.
Active components increase the load on each edge leaving them.
When the load reaches the edge length, the two ends are joined
before growth continues. Section~\ref{sec:grow} gives the precise rules.

We keep the merger edges in order and the active time $\lambda_C$ of
each set $C$ that occurs as a component. The \emph{roots} $R\supseteq Q$
are the vertices to which we may attach other vertices. We can choose
them after growth.

To \emph{prune} with roots $R$, first scan the merger edges in order.
Reject an edge if both components it joined contained a root just
before the merger, and accept it otherwise. Discard trees without a
root. Then, whenever a growth component was inactive for a positive
time, contains no root and has just one remaining edge leaving it,
delete its remaining vertices and their incident edges. Repeat until
no such component remains. This leaves one tree per root, possibly
just the root itself. Every component that was inactive for a positive
time, contains no root and still meets the forest has at least two
surviving edges leaving it (Section~\ref{sec:scan}).

In the first run the only root is $r$. Vertices discarded in this run
may still be visited later. In the second run the base $Q=K$ is known
from the start. The active times help us choose $J$, whose vertices
then become roots along with $K$. The vertices discarded in this run
are precisely those whose penalties the walk pays. Archer et
al.~\cite{abhk} also choose roots after growth in their analysis,
using vertices of an optimal solution.

\subsection{The algorithm}

Call the sets $C$ with $\lambda_C>0$ in the second run \emph{regions}.
They all avoid $K$. Since $T=\Odd(B)\subseteq K$, any $T$-join
crosses the boundary of each region an even number of times.
We give it a discount of $2\lambda_C$ for the first two crossings,
once per region.

\begin{algorithm}[H]
\caption{The $3/2$-approximation algorithm}\label{alg:main}
\begin{algorithmic}[1]
\Require a connected graph $G=(V,E)$, lengths $c\ge0$, penalties
  $\pi\ge0$ with $\pi_r=0$, a depot $r$
\Ensure a closed walk from $r$
\State Run the growth with base $\{r\}$, always active, and budgets
  $3\pi_v/8$ for $v\ne r$. Prune with $r$ as the only root
  (Section~\ref{sec:scan}) to obtain a tree $B$ on a vertex set
  $K\ni r$. Let $T=\Odd(B)$.
\State Run the growth afresh with base $K$, never active, and budgets
  $\pi_v/4$ for $v\notin K$. Let $\mathcal L$ be the family of growth
  sets $C$ with $\lambda_C>0$.
\State Compute a $T$-join $J$ that is a forest and minimizes
  $c(J)-2\sum_{C\in\mathcal L:\,d_J(C)>0}\lambda_C$
  (Section~\ref{sec:price} or Appendix~\ref{sec:combjoin}).
\State Prune the growth forest of Step~2 with root set $K\cup V(J)$,
  where $V(J)$ consists of the endpoints of the edges of $J$.
  Let $F$ be the resulting forest (Section~\ref{sec:attach}).
\State Return an Euler tour from $r$ of the multigraph $B+J+2F$, or the
  walk that stays at $r$ if this multigraph has no edges.
\end{algorithmic}
\end{algorithm}

Every component of $J$ with an edge has a leaf, which belongs to $T$
and hence to $K$. Thus $B+J$ connects all roots of Step~4 and has
even degrees. Adding two copies of $F$ preserves even degrees and
connects all surviving vertices to $r$. By
Theorem~\ref{thm:pricing}, some forest attains the minimum in
Step~3 over \emph{all} $T$-joins. We call a $T$-join that is a forest
a \emph{join forest}.

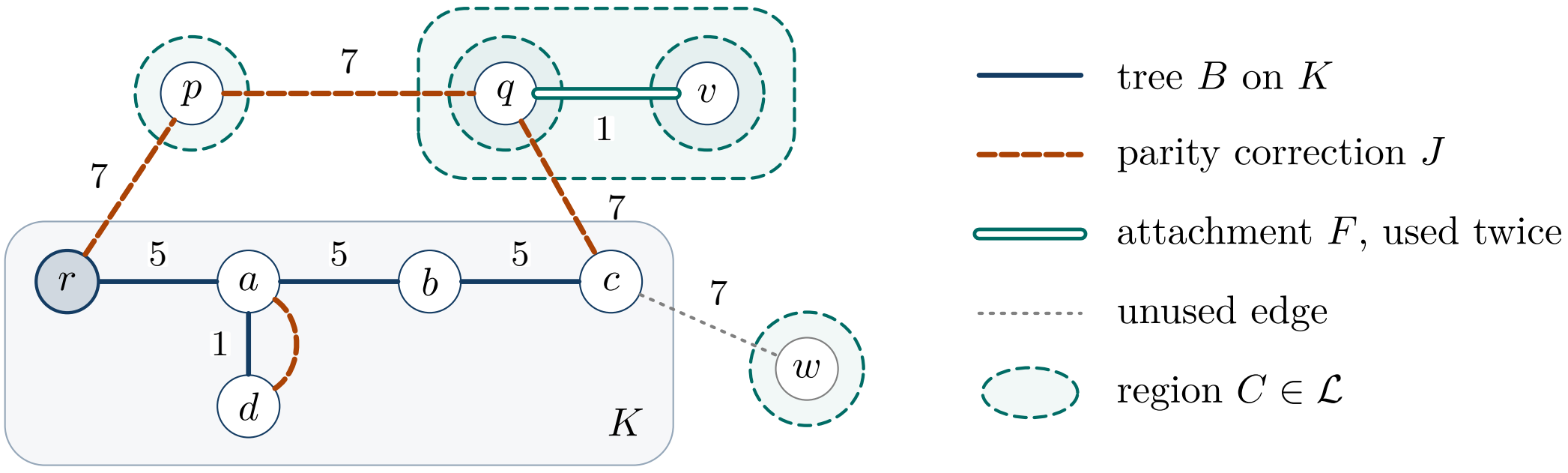
\begin{figure}[t]
\centering
\begin{tikzpicture}[x=1cm,y=1cm,line cap=round,every node/.style={font=\small},
  vtx/.style={point,inner sep=0pt,minimum size=5.5mm},
  jn/.style={draw=rust,line width=1.35pt,dash pattern=on 4pt off 1.6pt},
  att/.style={draw=sea,double,double distance=1.4pt,line width=.9pt},
  region/.style={draw=sea,densely dashed,thick,fill=sea!5},
  key/.style={font=\small,anchor=west}]
 \draw[navy!45,fill=navy!4,rounded corners=10pt] (-.55,-1.62) rectangle (5.35,.53);
 \node at (4.93,-1.24) {$K$};
 \draw[region] (1.1,1.66) circle (.50);
 \draw[region,rounded corners=12pt] (3.10,.91) rectangle (6.42,2.41);
 \draw[region,fill=sea!10] (3.87,1.66) circle (.50);
 \draw[region,fill=sea!10] (5.65,1.66) circle (.50);
 \draw[region] (6.53,-.77) circle (.50);
 \node[vtx,fill=navy!20,thick] (r) at (0,0) {$r$};
 \node[vtx] (a) at (1.6,0) {$a$};
 \node[vtx] (b) at (3.2,0) {$b$};
 \node[vtx] (c) at (4.8,0) {$c$};
 \node[vtx] (d) at (1.6,-1.10) {$d$};
 \node[vtx] (p) at (1.1,1.66) {$p$};
 \node[vtx] (q) at (3.87,1.66) {$q$};
 \node[vtx] (v) at (5.65,1.66) {$v$};
 \node[vtx,draw=black!50] (w) at (6.53,-.77) {$w$};
 \draw[treeedge] (r)--(a)--(b)--(c) (a)--(d);
 \draw[jn] (a) to[bend left=56] (d);
 \draw[jn] (r)--(p)--(q)--(c);
 \draw[att] (q)--(v);
 \draw[gray,dotted,thick] (c)--(w);
 \foreach \x/\y/\v in {0.8/.24/5,2.4/.24/5,4/.24/5,1.35/-.55/1,
                            .28/.93/7,2.49/1.94/7,4.74/1.35/1,4.85/.65/7,5.75/-.10/7}
   \node[font=\footnotesize,inner sep=.3pt,fill=white,rounded corners=.5pt] at (\x,\y) {$\v$};
 \draw[treeedge] (8.05,1.82)--(8.95,1.82); \node[key] at (9.13,1.82) {tree $B$ on $K$};
 \draw[jn] (8.05,1.12)--(8.95,1.12); \node[key] at (9.13,1.12) {parity correction $J$};
 \draw[att] (8.05,.42)--(8.95,.42); \node[key] at (9.13,.42) {attachment $F$, used twice};
 \draw[gray,dotted,thick] (8.05,-.28)--(8.95,-.28); \node[key] at (9.13,-.28) {unused edge};
 \draw[region] (8.5,-.98) ellipse (.42 and .22); \node[key] at (9.13,-.98) {region $C\in\mathcal L$};
\end{tikzpicture}
\caption{A running example. The labels give the lengths of all nine edges.
The segment and the arc from $a$ to $d$ are two uses of the same
edge. Penalties are zero at $r,a$, two at $v,w$, and eight elsewhere.
The dashed outlines show the regions of the second growth.}
\label{fig:output}
\end{figure}

In Figure~\ref{fig:output} the odd vertices of $B$ are $r,a,c,d$.
Both possible join forests use $ad$. The path $r,a,b,c$ has length $15$,
while $r,p,q,c$ has length $21$. The detour visits $p$ and $q$,
saving two penalties of eight each. It also makes $q$ a root, so
we can visit $v$ by traversing $qv$ twice. Only $w$ is omitted.
We will see why the tree can afford a copy of $ad$ in
Section~\ref{sec:partial} and why the join prefers the detour in
Section~\ref{sec:joinstep}.

\subsection{Combining the estimates}\label{sec:estimates}

Write $\bar X=V\setminus X$, $\pi(X)=\sum_{v\in X}\pi_v$ and
$\beta(X)=\sum_{v\in X}\beta_v$ for a budget vector $\beta$.
For any heights $y$ let $P(X)=\sum_{v\in X}(1-y_v)\pi_v$, so that
$P=P(V)$. The first estimate allows arbitrary budgets. This freedom
will be useful in Section~\ref{sec:strict}.

\Needspace{6\baselineskip}
\begin{restatable}[Tree estimate]{lemma}{LemFirst}
\label{lem:first}
Given $G$, $c$, $r$ and budgets $\beta_v\ge0$ with $\beta_r=0$, one can
construct in polynomial time a tree $B$ on a vertex set
$K\ni r$ with the following property. For every feasible solution
$(x,y)$ of~\eqref{eq:lp} there is a vector $u\ge0$ supported on the
edges of $B$ such that $x/2+u$ is a fractional $\Odd(B)$-join and
\begin{equation}\label{eq:first}
 c(B)+c(u)+2\beta(\bar K)
 \ \le\ L+2\sum_{v\in V}(1-y_v)\beta_v
           +2\sum_{v\in K}(1-y_v)\beta_v .
\end{equation}
\end{restatable}

Only the analysis of Algorithm~\ref{alg:main} needs $u$. This vector
supplements $x/2$ wherever an odd cut receives less than one unit. The term $2\beta(\bar K)$
reserves part of the bound for vertices left out of the tree. The
next estimate shows how much we need.

\Needspace{13\baselineskip}
\begin{restatable}[Prize-earning parity correction]{lemma}{LemSecond}
\label{lem:second}
Given $G$, $c$, $\pi$, a nonempty set $K\subseteq V$ and an even set
$T\subseteq K$, one can construct in polynomial time a
multigraph $M$ with $\Odd(M)=T$ in which every connected component with
an edge meets $K$. Let $W=K\cup V(M)$, where $V(M)$ is the set of ends
of the edges of $M$. Then for every $y\in[0,1]^V$ and every
$z\in\mathbb R_{\ge0}^E$ such that
\[
 z(\delta(S))\ge1 \ \text{ for every $T$-odd cut $\delta(S)$}\qquad
 \text{and}\qquad
 z(\delta(S))\ge y_{\max}(S) \ \text{ for every $S\subseteq V\setminus K$},
\]
we have
\begin{equation}\label{eq:second}
 c(M)+\pi(\bar W)\ \le\ c(z)+\tfrac34\pi(\bar K)+\tfrac14 P(\bar K).
\end{equation}
\end{restatable}

\begin{proof}[Proof of Theorem~\ref{thm:main} from the lemmas]
Step~1 of Algorithm~\ref{alg:main} applies Lemma~\ref{lem:first}
with $\beta_v=3\pi_v/8$. Steps~2--4 apply Lemma~\ref{lem:second}
to the resulting $K$ and $T=\Odd(B)$, producing $M=J+2F$.
Since every component of $M$ with an edge meets $K$, the multigraph
$B+M$ is connected on $W$ and has even degrees. The walk returned in
Step~5 therefore costs $c(B)+c(M)+\pi(\bar W)$.

Fix any feasible $(x,y)$ and put $z=x/2+u$, with $u$ as in
Lemma~\ref{lem:first}. This $z$ is a fractional $T$-join. It also
satisfies $d_z(S)\ge d_x(S)/2\ge y_{\max}(S)$ for $S\subseteq\bar K$,
since $r\in K$. Thus $z$ qualifies for Lemma~\ref{lem:second}.
Substituting the budgets and $c(z)=L/2+c(u)$ gives
\[
\begin{aligned}
 c(B)+c(u)+\tfrac34\pi(\bar K)
   &\le L+\tfrac32P(K)+\tfrac34P(\bar K),\\
 c(M)+\pi(\bar W)
   &\le \tfrac12L+c(u)+\tfrac34\pi(\bar K)
           +\tfrac14P(\bar K).
\end{aligned}
\]
Adding the inequalities cancels $c(u)$ and $\tfrac34\pi(\bar K)$, giving
\begin{equation}\label{eq:slack}
 c(B)+c(M)+\pi(\bar W)
 \ \le\ \tfrac32 L+\tfrac32P(K)+P(\bar K)
 \ \le\ \tfrac32(L+P).
\end{equation}
Since the walk is independent of $(x,y)$, it satisfies~\eqref{eq:slack} for every feasible solution.
\end{proof}

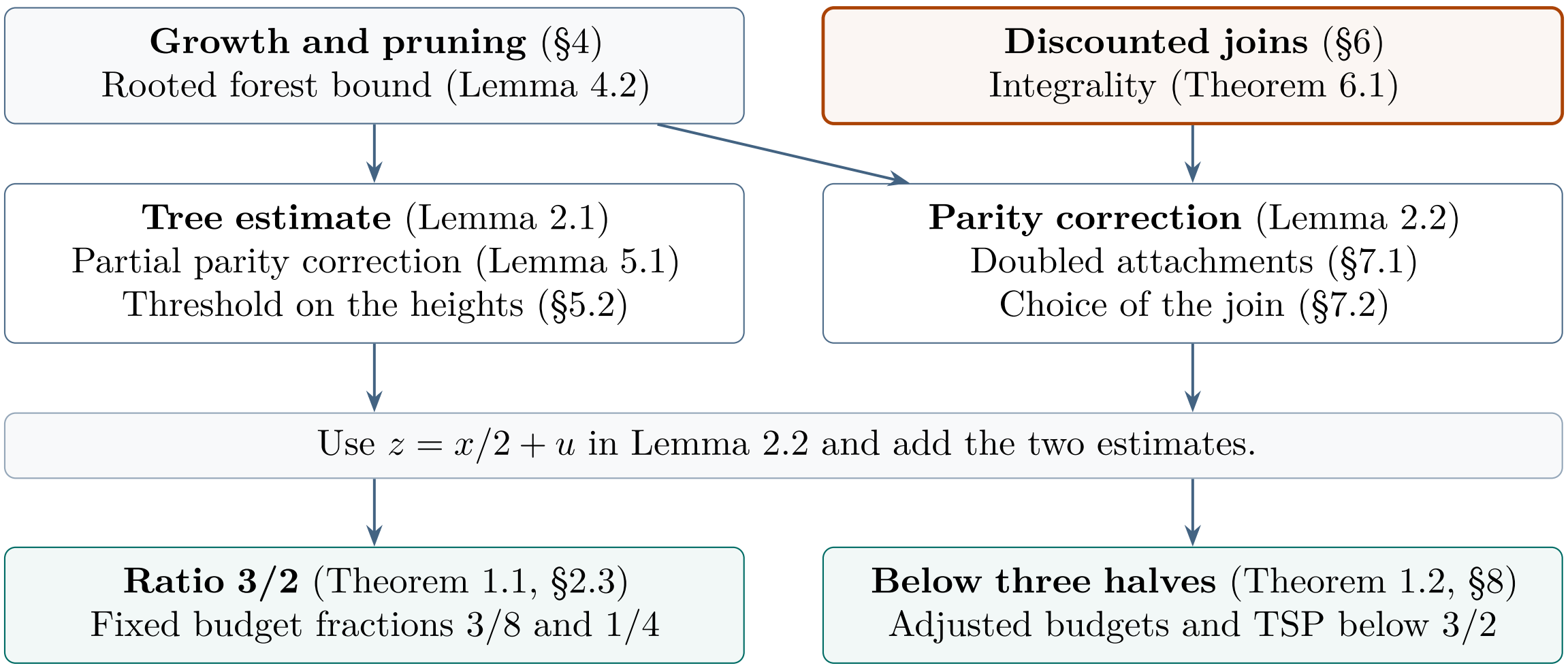
\begin{figure}[t]
\centering
\begin{tikzpicture}[
  x=1cm,y=1cm,every node/.style={font=\small},
  proofbox/.style={draw=navy!75,rounded corners=3pt,align=center,
    text width=6.9cm,inner xsep=4pt,inner ysep=5pt,fill=navy!3},
  resultbox/.style={proofbox,draw=sea,fill=sea!5},
  proofarrow/.style={draw=navy!80,line width=.75pt,-{Stealth[length=2.1mm]}}]
  \node[proofbox] (grow) at (0,0) {
    \textbf{Growth and pruning} (\S\ref{sec:growth})\\
    Rooted forest bound (Lemma~\ref{lem:ordinary})};
  \node[proofbox,draw=rust,fill=rust!5,line width=.9pt] (join) at (7.95,0) {
    \textbf{Discounted joins} (\S\ref{sec:price})\\
    Integrality (Theorem~\ref{thm:pricing})};
  \node[proofbox,fill=white] (tree) at (0,-1.92) {
    \textbf{Tree estimate} (Lemma~\ref{lem:first})\\
    Partial parity correction (Lemma~\ref{lem:partial})\\
    Threshold on the heights (\S\ref{sec:threshold})};
  \node[proofbox,fill=white] (correct) at (7.95,-1.92) {
    \textbf{Parity correction} (Lemma~\ref{lem:second})\\
    Doubled attachments (\S\ref{sec:attach})\\
    Choice of the join (\S\ref{sec:joinstep})};
  \draw[proofarrow] (grow)--(tree);
  \draw[proofarrow] (join)--(correct);
  \draw[proofarrow] ([xshift=2.75cm]grow.south)--([xshift=-2.75cm]correct.north);
  \node[proofbox,text width=14.85cm,inner ysep=4pt,draw=navy!45] (combine)
    at (3.975,-3.69) {Use \mbox{$z=x/2+u$} in Lemma~\ref{lem:second} and add the two estimates.};
  \node[resultbox] (main) at (0,-5.24) {
    \textbf{Ratio $\boldsymbol{3/2}$} (Theorem~\ref{thm:main}, \S\ref{sec:estimates})\\
    Fixed budget fractions $3/8$ and $1/4$};
  \node[resultbox] (strict) at (7.95,-5.24) {
    \textbf{Below three halves} (Theorem~\ref{thm:strict}, \S\ref{sec:strict})\\
    Adjusted budgets and TSP below $3/2$};
  \draw[proofarrow] (tree.south)--(tree.south |- combine.north);
  \draw[proofarrow] (correct.south)--(correct.south |- combine.north);
  \draw[proofarrow] (main.north |- combine.south)--(main.north);
  \draw[proofarrow] (strict.north |- combine.south)--(strict.north);
\end{tikzpicture}
\caption{Structure of the proof of the two approximation guarantees.
Both estimates use the threshold bound~\eqref{eq:weighted},
with base $\{r\}$ in Section~\ref{sec:first} and $K$ in
Section~\ref{sec:second}. Appendices~\ref{sec:extras}\ifquotas,
\ref{sec:combjoin} and~\ref{sec:quota}\else\ and~\ref{sec:combjoin}\fi{}
cover discounted joins. Appendix~\ref{sec:apps} applies the results to
edge penalties and prescribed endpoints.}
\label{fig:roadmap}
\end{figure}

The walk pays the full penalty at each vertex it misses. In the
bound, however, every vertex outside $K$ contributes just its LP
penalty, even if the walk eventually visits it. Section~\ref{sec:strict}
uses the resulting slack of $\tfrac12P(\bar K)$.
Figure~\ref{fig:roadmap} shows how the two estimates fit together.

\subsection{How the tree pays for parity}

Both estimates start from the same \emph{rooted forest bound}.
Suppose we grow with budgets $\beta$ and prune with roots $R$,
leaving a forest $A$ on $W$. Write $\Lambda(R)$ for the total active
time of components containing no root. Lemma~\ref{lem:ordinary} gives
\[
  c(A)+2\beta(\bar W)\le 2\Lambda(R).
\]
In the first growth $A=B$, $W=K$ and $R=\{r\}$. To make the degrees
even on any prescribed set $U\subseteq K\setminus\{r\}$ by copying
tree edges, it suffices to add $2\beta(U)$ to the right-hand side
(Lemma~\ref{lem:partial}). This is an increase in the \emph{bound}.
The copies themselves can cost more. In Figure~\ref{fig:output},
take $U=\{a\}$. The budget at $a$ is zero, yet we need a copy of an
incident edge.

Keep $B$ fixed and repeat just the acceptance test on the first
growth, now with roots $K\setminus U$. Each odd-degree vertex in $U$
has a unique path of accepted edges to a root. The path lies in $B$
since both ends do and the growth edges form a tree. Copy each edge
used by an odd number of these paths. This makes every vertex of $U$
even. Write $I$ for the copied edges.

To bound $c(B)+c(I)$, pause the first growth between mergers and budget
exhaustions. Each active component adds one unit of load per unit of
time to every edge leaving it. Each edge of $B$ becomes tight, so
$c(B)+c(I)$ is the integral of the sum of the degrees of the active
components in $B+I$. Count $B$ with root $r$ and $I$ with roots
$K\setminus U$.

In each count, first include \emph{all} degrees. By the merger order,
the edges between current components form a forest on these components,
with at most one component containing a root in each tree
(Section~\ref{sec:scan}). Ignore isolated components. A tree on $k$
components has degree sum $2(k-1)$, so we can allow two per component
without a root. Subtracting the inactive degrees leaves a term $2-d$
for each inactive component of degree $d>0$ without a root
(Section~\ref{sec:count}).

Pruning makes all these terms nonpositive for $B$. For $I$ the only
possible loss is $+1$ when an inactive component $C$ avoids
$K\setminus U$ and just one copy leaves it. Every tree vertex in
$C$ then belongs to $U$, so $d_B(C)+d_I(C)$ is even. Pruning rules
out $d_B(C)=1$, hence at least three tree edges leave $C$.
The saving $2-d_B(C)\le-1$ offsets the loss at the very same component.

Since $I\subseteq B$, any component incident to a copy meets $K$.
Thus only active components meeting $K$ but avoiding $K\setminus U$
can count twice. Components avoiding $K\setminus U$ spend at most
$\beta(\bar K)+\beta(U)$ in total. Of this amount, components disjoint
from $K$ spend exactly $\beta(\bar K)$ (Lemma~\ref{lem:prune}(c)).
This leaves at most $\beta(U)$ units of time for the second count,
explaining the extra $2\beta(U)$.

We then let $U$ consist of the tree vertices below a uniform
threshold $t$ in $(0,1]$. For a $T$-odd shore $S$ avoiding $r$, the
event $t>y_{\max}(S)$ has probability $1-y_{\max}(S)$. On this event
the copies must cross the cut. Thus their expected contribution is
at least $1-y_{\max}(S)$, while $x/2$ supplies at least $y_{\max}(S)$.
Averaging the copies gives $u$. The same threshold also bounds
$\Lambda(\{r\})$ in terms of the LP length and the budgets
(Section~\ref{sec:threshold}).

A vertex of $K$ occurs in both sums in~\eqref{eq:first}, once for growth and once for
parity. To obtain the coefficient $3/2$ on its LP penalty we take
$4\beta_v=3\pi_v/2$. This gives the first budget $3\pi_v/8$.

\subsection{Why detours earn a discount}\label{sec:overview-second}

In the second growth, fix a join forest $J$ and prune with roots
$R=K\cup V(J)$. With budgets $\pi_v/4$, doubling the rooted forest
bound gives $2c(F)+\pi(\bar W)\le4\Lambda(R)$. Each region $C$
reached by $J$ gains a root, saving $4\lambda_C$ in this bound.
A visit guarantees two crossings, each carrying $\lambda_C$ units
of load. Thus we can discount the join by $2\lambda_C$ and still
keep the reduced lengths nonnegative.

Subtract all loads to get the reduced lengths
$\ell_e=c_e-\sum_{C:\,e\in\delta(C)}\lambda_C\ge0$, then charge the
toll $\lambda_C$ again for each crossing beyond the second. Writing
$[a]_+=\max\{a,0\}$, we obtain the discounted cost of any edge vector
$w\ge0$,
\[
 \Phi(w)=c(w)-\sum_{C\in\mathcal L}\lambda_C\min\{d_w(C),2\}
        =\ell(w)+\sum_{C\in\mathcal L}\lambda_C[d_w(C)-2]_+ .
\]
This agrees with Step~3 on joins. For the fractional join $z$ in
Lemma~\ref{lem:second}, we need a join forest $J$ with $\Phi(J)\le\Phi(z)$.
An ordinary decomposition can lose a discount. If a cut is crossed
zero or four times with equal probability, the mean is two, yet on
average we pay for one excess crossing.

\paragraph{Why the discount survives rounding.}
Growth edges have reduced length zero and connect each region from
within. We bound the use of each other edge and give each region an
allowance for crossings beyond two. These bounds enter the cost
linearly. It suffices to realize each vertex of the polyhedron of
feasible bounds by a join forest (Proposition~\ref{prop:capacities}).

Fix such a vertex and a fractional join realizing it. Contract the
maximal regions of zero allowance. Prescribe degree two at each
contracted region, with a loop that can take both units. In a
decomposition into integral solutions with these degrees, each
solution either misses the region or passes through it once
(Figure~\ref{fig:block}). Reconnect each passage along the growth
tree inside the region. Each nested region induces a subtree, so the
passage crosses its boundary at most twice. Deleting cycles gives
join forests.

For the remaining regions we control only the mean number of
crossings. The key is to move the fractional join a short distance
toward each resulting forest. At a vertex no allowance can be
lowered. Thus wherever the allowance is positive the number of
crossings starts above two and stays above two for a short step.
Where it is zero, every forest respects the bound of two. The excess
therefore varies linearly along each step. The new bounds average
to at most the original vertex in every coordinate. By upward closure
and extremality, each step must preserve every bound. This forces
each forest to realize the vertex.

\paragraph{Returning to the estimate.}
By Theorem~\ref{thm:pricing} we can now choose $J$ with $\Phi(J)\le\Phi(z)$.
Restoring the discount for a region costs $2\lambda_C$, while reaching
it saved $4\lambda_C$ in the attachment bound. Hence
\[
 c(J)+2c(F)+\pi(\bar W)\le \Phi(J)+4\Lambda(K)\le\Phi(z)+4\Lambda(K).
\]
The fractional join earns a discount of $\min\{d_z(C),2\}\ge y_{\max}(C)$
per unit of active time of $C$. This leaves at most
$4-y_{\max}(C)=3+(1-y_{\max}(C))$. Section~\ref{sec:joinstep} shows how
these two terms yield $\tfrac34\pi(\bar K)$ and $\tfrac14P(\bar K)$
in~\eqref{eq:second}.

\subsection{Below three halves}\label{sec:overview-strict}

For the improvement below $3/2$ we solve~\eqref{eq:lp} and use the
optimal heights. We cannot count on many vertices lying outside $K$.
The slack in~\eqref{eq:slack} lets us save on vertices of small height
whether or not they end up in the tree. Let $\eta=\varepsilon/2$.

\paragraph{First walk.}
Adding~\eqref{eq:first} and~\eqref{eq:second} bounds the cost by
$\tfrac32L$ plus a multiple of each penalty $\pi_v$. With first
budget $b\pi_v$, the coefficient of $\pi_v$ is $4b(1-y_v)$ in the
tree and $1-y_v/4-2by_v$ outside. We keep $b=3/8$ for vertices with
$1-y_v\le\eta$. For the others we lower $b$ to
$\rho=(3+\eta)/(8(1+\eta))$, chosen so that the two coefficients
agree at $1-y_v=\eta$. Beyond this point the coefficient in the tree
is larger. Since $4\rho=\tfrac32-\eta/(1+\eta)$, we save at least
$\eta/(1+\eta)$ times $(1-y_v)\pi_v$ wherever such a vertex ends up.
Writing $P_{\mathrm{low}}$ for the part of $P$ due to these vertices,
the first walk costs at most $\tfrac32(L+P)-\eta P_{\mathrm{low}}/(1+\eta)$.

\paragraph{Second walk.}
A tour through the vertices with $1-y_v\le\eta$, computed by the
assumed TSP algorithm, has length at most $(\tfrac32-\tfrac\eta2)L$,
and the penalties for missed vertices total at most $P_{\mathrm{low}}/\eta$.

\paragraph{Combination.}
Give the first walk weight $1-\eta^2$ and the second weight $\eta^2$.
The second walk contributes at most $\eta P_{\mathrm{low}}$ in penalties.
The saving in the first walk's bound offsets
$(1-\eta^2)\eta P_{\mathrm{low}}/(1+\eta)=(1-\eta)\eta P_{\mathrm{low}}$
of this amount. At most $\eta^2 P_{\mathrm{low}}\le\eta^2P$ remains
to add to $(1-\eta^2)\tfrac32P$. Thus the cheaper walk costs at most
\[
 \Bigl(\frac32-\frac{\eta^3}2\Bigr)L+\Bigl(\frac32-\frac{\eta^2}2\Bigr)P
 \ \le\ \Bigl(\frac32-\frac{\varepsilon^3}{16}\Bigr)(L+P).
\]
The small weight needed to control the second walk's penalties reduces
the saving on length from order $\eta$ to order $\eta^3$.
Archer et al.~\cite{abhk} compare a primal--dual
walk with a tour on vertices selected by growth. Goemans~\cite{goemans}
uses LP threshold rounding~\cite{bgsw} for the second tour. Here the
heights defining that tour also determine the first walk's budgets.

\section{Comparison with related techniques}\label{sec:related}

\paragraph{Trees and parity for prize-collecting TSP.}
Blauth and N\"agele~\cite{bn} introduced a tree decomposition for
PCTSP that is also used in~\cite{bkn,li}. Its proof follows the
branching packing arguments of Bang-Jensen, Frank and Jackson~\cite{bfj}
and Post and Swamy~\cite{ps}. The distribution of the trees links
their cost to the fractional solution. We use a single
tree built by primal--dual growth. As in Li's analysis~\cite{li}, a
threshold on the heights determines which odd-degree vertices need
paths to vertices at or above it. The merger order determines our
paths. By copying only edges used by an odd number of paths, we can
bound the cost of the copies together with that of the tree.

\paragraph{Primal--dual growth for prize-collecting problems.}
The method of Goemans and Williamson~\cite{gw} builds on the Steiner
forest algorithm of Agrawal, Klein and Ravi~\cite{akr}. After contracting
the first tree, our second growth keeps the depot component inactive,
as in Goemans and Williamson~\cite[Section~4.3.1]{gw}. Our first growth
keeps it active, as in the rooted variant described by Archer et
al.~\cite{abhk}. They credit this modification to Johnson, Minkoff
and Phillips~\cite{jmp}, whose
unrooted algorithm was analyzed by Feofiloff, Fernandes, Ferreira and
de~Pina~\cite{fffp}.

Archer, Bateni, Hajiaghayi and Karloff~\cite{abhk} used modified
penalties to obtain ratios below two for prize-collecting Steiner
tree and TSP. For roots chosen after growth, they bound the cost of a
pruned forest by twice the total active time of components avoiding
the roots. We derive this bound in Section~\ref{sec:count}. In
Section~\ref{sec:first} we apply the underlying degree count to two
forests with different root sets. Whenever a leaf in the forest of
copies costs an extra unit, a branch in the tree offsets it. Ahmadi et al.~\cite{aghjm}
achieved $1.7994$ for prize-collecting Steiner tree by changing the
penalties between runs. In our second run the active times outside
the first tree determine the tolls for parity correction.

\paragraph{Growth that pays for parity.}
Zhao, Liu and Xiao~\cite{zlx} use two growth rates to pay jointly for
a rooted forest and parity correction in multiple-depot TSP. Alimi and
Ruderer~\cite{ar} use this two-speed growth for multi-path TSP. Both
problems require visiting every vertex. Alimi, M\"omke and
Ruderer~\cite[Algorithm~1, lines~5--8]{amr} recover visits in
prize-collecting ordered TSP by a rooted forest that picks up additional
vertices before a shortest join is taken. In our algorithm the join
itself picks up vertices, and it determines the roots of the subsequent
forest.

\paragraph{Penalties on degrees.}
Degree bounds on individual vertices of a $T$-join fit the matching
framework of Edmonds and Johnson~\cite{ej} (see~\cite[Sections~36.4--36.5]{schrijver}).
Friggstad and Mousavi~\cite{fm} use such bounds for subset TSP. After contracting
disjoint regions, our tolls penalize degrees above two. A related
penalty occurs in the star reconnection relaxation of Gupta, Sohrabi
and Tun\c{c}el~\cite{gst} for graphic TSP (Appendix~\ref{sec:extras}).
Our regions may be nested, and we must control the excess for each
region separately.

\paragraph{Rural postman and routing reductions.}
Li, Li, Li, Xie and Yang~\cite[Theorem~1.1 and Remark~5.5]{rpp}
give a randomized algorithm with ratio below $3/2$ for the rural
postman problem and describe a derandomized variant. In a separate
reduction to metric TSP~\cite[Section~6]{rpp}, they replace each
required edge by a long chain, following Lampis~\cite{lampis}.
For optional edges they give a ratio below $1.6$~\cite{rural}.
Li~\cite{stroll} extends the
$\Phi$-TSP framework of Traub, Vygen and Zenklusen~\cite{tvz} to
optional visits, reducing prize-collecting stroll and related problems
to PCTSP with an arbitrarily small loss in the ratio.
Appendix~\ref{sec:apps} uses both lines of work.

\section{Growth and the cost of a rooted forest}\label{sec:growth}

The two runs of Algorithm~\ref{alg:main} use the same forest bound.
We prove it here for an arbitrary base $Q$ and any roots $R\supseteq Q$.
The base determines how growth starts and which component can grow
without spending a budget. The roots determine where paths may end.
Changing the roots after growth leaves all the merger times unchanged.

\subsection{Growth}\label{sec:grow}

\paragraph{One balance per component.}
Start with the nonempty base $Q$ as one component and every $v\notin Q$
as a singleton with balance $\beta_v\ge0$. Put $\beta_v=0$ on $Q$.
The component containing $Q$ is the \emph{base component}. It has
no use for a balance and is either always active or never active,
as specified for the run. Every other component is active exactly
while its balance is positive.

\Needspace{10\baselineskip}
Start the \emph{growth forest} $D$ with vertex set $V$ and no edges.
Every edge starts with load zero. Time runs continuously, subject to
the following rules.
\begin{enumerate}[label=(G\arabic*),leftmargin=*]
\item Each active component raises the load of every edge leaving it
at rate one. If it is disjoint from $Q$, its balance falls at rate
one. Thus an active component disjoint from $Q$ with five edges
leaving it spends one unit of budget per unit of time and contributes
one unit of load to \emph{each} of the five edges.
\item An edge is \emph{tight} when its load equals its length. Whenever
a tight edge joins distinct components, add it to $D$ and merge the
components. Add their balances, discarding the balance if the merger
reaches the base component. Process ties one edge at a time in a fixed
order, skipping edges whose ends are already in the same component.
Complete all such mergers before advancing time or stopping, including
at time zero.
\item Stop when just one component remains or no component is active.
\end{enumerate}

For a component disjoint from $Q$, its balance is the potential
of Archer et al.~\cite[Section~2 of the conference version]{abhk}.
One can equivalently spend the individual budgets in each component
in a fixed vertex order, as in Ahmadi et al.~\cite[Section~2]{aghjm}.
Components never split. Only the sum of their remaining budgets
determines when they become inactive, so pooling gives the same
mergers and times.

We call the current components of the growth its \emph{parts}, to
distinguish them from the components of a forest. After identifying
$Q$ to one vertex, the components of the edges added so far are exactly
the current parts. Thus $D$ is a forest even after this identification.
For an always active base, growth ends with one part. Indeed, while
another part remains, some edge leaves the base component by
connectivity, and its load increases.

The sets occurring as components are the \emph{growth sets}. They
form a laminar family. For each such set $C$, let $\lambda_C$ be the
total time for which $C$ is an active component. A growth set disjoint
from $Q$ is \emph{frozen} if it is an inactive component for a positive
time. A set that exhausts its budgets just as it merges is therefore
not frozen. A frozen set may later become part of an active component.
For an active base and uniform budgets, Gholami et al.~\cite[Section~3]{ghjmy}
also give tight edges priority and record only components that
stay inactive for a positive time.

\paragraph{Time away from a set.}
For each $R\supseteq Q$ let
\[
  \Lambda(R)=\sum_{C:\,C\cap R=\varnothing}\lambda_C .
\]
This is the total active time of components avoiding $R$, counting
simultaneously active components separately. In particular,
\begin{equation}\label{eq:time}
  \Lambda(R)\le\beta(\bar R).
\end{equation}
Indeed, track the sum of the balances of the current components
disjoint from $R$. It starts at $\beta(\bar R)$ and decreases at
rate one for each such active component. A merger preserves the
sum or decreases it, since a balance can cease to count when its
component reaches $R$.

\paragraph{Lengths from loads.}
The final load of an edge $e$ is $\sum_{C:\,e\in\delta(C)}\lambda_C$.
It cannot exceed $c_e$, since the ends of a tight edge are joined
before time advances. Every edge in $D$ was tight when added and never gained
load again. Multiplying by $w_e$ and summing gives, for every
$w\in\mathbb R_{\ge0}^E$,
\begin{equation}\label{eq:load}
 c(w)\ \ge\ \sum_C \lambda_C d_w(C),
 \qquad\text{with equality if $w$ is supported on $D$.}
\end{equation}
The sum includes the base component whenever it is active.
For an edge of $D$, the length is the time accumulated on its two
sides, counting simultaneous growth twice. For a multiset $A$ of
growth edges, equality
in~\eqref{eq:load} says that $c(A)$ is the integral over time of
the sum of the degrees $d_A(C)$ of the active parts. Thus we can
bound lengths by counting edges at one instant.

\subsection{Choosing the roots and pruning}\label{sec:scan}

Fix $R\supseteq Q$. A set is \emph{rooted} if it meets $R$ and
\emph{rootless} otherwise. Temporarily identify all roots and make a
Kruskal-like scan~\cite{kruskal} of $D$ in merger order. Accept an
edge if it joins distinct components of the accepted forest and
reject it otherwise. The order is already given, so no sorting
is needed. Related scans after identifying designated sets of vertices
appear in Gholami et al.~\cite[proof of Lemma~53]{ghjmy}
and Li~\cite[Appendix~I.5]{lilmp}.

After each prefix of the scan, the components of the accepted forest
are the original growth components at that stage, with all rooted
components identified into one. This holds initially since $Q\subseteq R$.
Each next edge joins two distinct growth components. Its ends are
already connected in the scan exactly when both components are rooted,
and either decision preserves the assertion. Thus one may simply
reject a growth edge if and only if both components it joined
contained a root at the time of the merger.

Split the roots again. In every final growth component that meets $R$,
each vertex has a unique path of accepted edges to a root. Indeed,
before splitting there was a unique path to the identified vertex,
and a path between distinct roots would have given a cycle.

\paragraph{Why the merger order matters.}
Pause the growth at any stage. Consider the accepted edges that go
between current parts. These form a forest on the parts, even after
identifying all rooted parts. To see this, identify the roots and
contract the \emph{entire} accepted prefix in the final accepted
forest. By the prefix property just proved, the resulting vertices
are precisely the desired parts, with the rooted ones identified.
Every accepted prefix edge was internal to a current part. The
remaining edges form a forest, and we may now take any subset of them.
We will use this last freedom for the copies of tree edges.

\begin{figure}[tb]
\centering
\begin{tikzpicture}[x=1.05cm,y=1cm, every node/.style={font=\small}]
 \foreach \i/\title in {0/growth forest,1/accepted edges,2/after pruning}{
 \begin{scope}[xshift=\i*5cm]
  \coordinate (r) at (0,0); \coordinate (a) at (1.1,0);
  \coordinate (b) at (2.2,0); \coordinate (c) at (3.3,0);
  \coordinate (d) at (2.2,-1); \coordinate (e) at (3.3,-1);
  \ifnum\i<2
   \draw[outline,fill=sea!5,rounded corners=9pt] (1.81,-1.42) rectangle (3.69,-.61);
  \fi
  \ifnum\i=0
   \draw[draw=black!80] (r)--node[above]{4}(a)--node[above]{1}(b)--node[above]{5}(c)
     (b)--node[pos=.44,left=1.5pt,inner sep=0pt]{3}(d)--node[fill=white,inner sep=.7pt]{2}(e);
  \else
   \draw[treeedge] (r)--(a); \draw[treeedge] (a)--(b);
   \ifnum\i=1
    \draw[treeedge] (b)--(d); \draw[treeedge] (d)--(e); \draw[gray,dotted,thick] (b)--(c);
   \fi
  \fi
  \foreach \n in {a,b} \node[point] at (\n) {$\n$};
  \ifnum\i<2 \foreach \n in {d,e} \node[point] at (\n) {$\n$};\fi
  \foreach \n in {r,c} \node[point,fill=navy!20,thick] at (\n) {$\n$};
  \node at (1.65,-1.88) {\title};
 \end{scope}}
\end{tikzpicture}
\caption{Pruning with roots $r$ and $c$ (shaded vertices). The left
panel shows the growth forest $D$ in merger order. At the fifth
merger the component of $b$ already contains $r$, so the scan rejects
$bc$ (middle). If $\{d,e\}$ is the only frozen growth set, pruning
deletes it because it is rootless and its only remaining boundary edge
is $bd$. Thus $bd$ and $de$ were accepted but do not survive, while
$c$ survives as an isolated root (right).}
\label{fig:scan}
\end{figure}
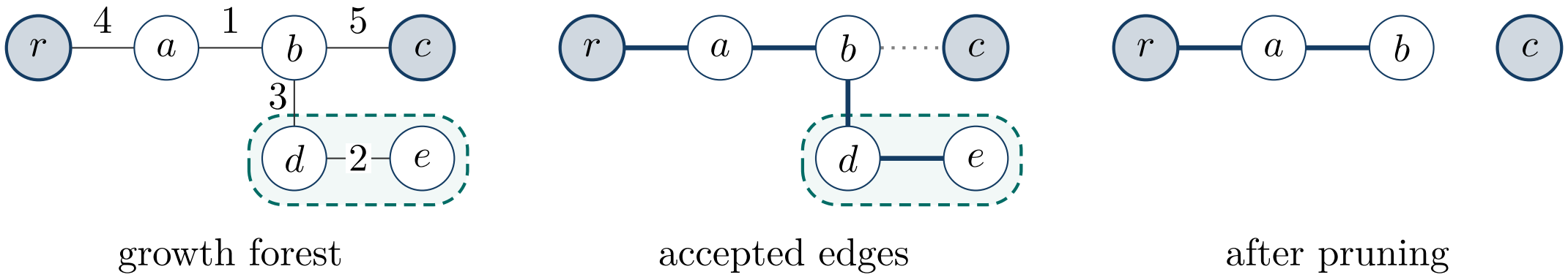

\paragraph{Pruning.}
Start with all vertices and the accepted edges. Discard all rootless
final growth components. Then, as long as possible, choose a frozen
rootless growth set $C$ with exactly one \emph{remaining boundary edge},
that is, one remaining edge with exactly one end in $C$. Delete all
remaining vertices of $C$ and their incident edges. Break ties in a
fixed order. Each deletion removes at least one vertex, so there are at most
$|V|$ deletions. Let $W$ and $A$ be the surviving vertices and edges.
All deleted sets are rootless, so $Q\subseteq R\subseteq W$.
Figure~\ref{fig:scan} shows an example.

\Needspace{6\baselineskip}
\begin{lemma}[Pruning]\label{lem:prune}
The surviving vertices $W$ and edges $A$ have the following properties.
\begin{enumerate}[label=(\alph*)]
\item Each tree of $(W,A)$ contains exactly one root.
\item Every frozen growth set $C$ with $C\cap R=\varnothing$ and
$C\cap W\ne\varnothing$ has at least two edges of $A$ in $\delta(C)$.
\item The active time away from the surviving vertices is exactly
$\Lambda(W)=\beta(\bar W)$.
\end{enumerate}
\end{lemma}
\begin{proof}
(a) After discarding the rootless final components, each remaining
tree has exactly one root by the scan property. Consider the deletion
of a frozen rootless set $C$. For any surviving vertex outside $C$,
the path to its root has both ends outside $C$. If it entered $C$,
it would have to leave by a different edge, but only one boundary
edge remains. Thus each surviving vertex keeps its path to its root.

(b) Take $v\in C\cap W$. By (a) the path from $v$ to its root leaves
$C$, since $C$ is rootless. If just one edge of $A$ left $C$, pruning
would have deleted $C$.

(c) Take the rootless final components and all growth sets chosen
for deletion. We take each original set, even if some of its vertices
were already gone when it was chosen. Their inclusion-maximal
members are disjoint by laminarity and cover $\bar W$. Each such
set $X$ had balance zero at its merger or, if it was a final
component, at termination. This holds for frozen sets by definition
and for discarded final components by the stopping rule. Up to that point all mergers
involving vertices of $X$ were internal to $X$, and $X$ avoids $Q$.
Consequently
\[
                 \beta(X)=\sum_{C\subseteq X}\lambda_C .
\]
All these times count towards $\Lambda(W)$. Summing over the disjoint
sets $X$ gives $\beta(\bar W)\le\Lambda(W)$, and~\eqref{eq:time}
gives the reverse inequality.
\end{proof}

\subsection{Counting degrees at one instant}\label{sec:count}

Fix any subset $A$ of the edges accepted in the \emph{completed}
scan with roots $R$. Now look back at an instant between growth events.
Call a current part $C$ incident if $d_A(C)>0$. The preceding
contraction argument gives
\[
 \sum_{C\text{ current}} d_A(C)
 \ \le\ 2\,\bigl|\{C:C\text{ is incident and rootless}\}\bigr| .
\]
Indeed, no edge of $A$ joins two distinct rooted parts, since both
would still contain a root at the merger and the scan would reject
the edge. Identifying the rooted parts therefore preserves the degree
sum. Each nontrivial tree on $k$ vertices of the contracted forest
has $k-1$ edges and at least $k-1$ rootless vertices.

We want the degrees of \emph{active} parts only. Subtract the inactive
degrees on both sides and drop the nonpositive contributions of
inactive rooted parts. We obtain
\begin{equation}\label{eq:degrees}
 \sum_{C\text{ active}}d_A(C)
 \ \le\ \sum_{\substack{C\text{ active, incident}\\\text{and rootless}}}2
   \quad+\ \sum_{\substack{C\text{ inactive, incident}\\\text{and rootless}}}
         (2-d_A(C)).
\end{equation}
Even an active \emph{rooted} part contributes its degree on the left.
On the right, each active incident rootless part contributes two.
Each inactive incident rootless part contributes $+1$ at degree one, zero
at degree two and at most $-1$ at degree three or more.

\Needspace{7\baselineskip}
\begin{lemma}[Rooted forest bound]\label{lem:ordinary}
If pruning with roots $R$ leaves the forest $A$ on $W$, then
\begin{equation}\label{eq:ordinary}
                 c(A)+2\beta(\bar W)\ \le\ 2\Lambda(R).
\end{equation}
\end{lemma}
\begin{proof}
Every inactive incident rootless part is frozen and meets $W$, so
Lemma~\ref{lem:prune}(b) gives it degree at least two. The last sum
in~\eqref{eq:degrees} is thus nonpositive. Each active part counted
on the right meets $W$ and avoids $R$. Its time is included in
$\Lambda(R)-\Lambda(W)$. Integrating and using~\eqref{eq:load} yields
\[
              c(A)\le 2\bigl(\Lambda(R)-\Lambda(W)\bigr).
\]
Now use $\Lambda(W)=\beta(\bar W)$ from Lemma~\ref{lem:prune}(c).
\end{proof}

The proof discarded the saving at every inactive rootless part of
degree at least three. In Section~\ref{sec:first} we use this saving
to copy some edges of the tree.

\paragraph{Comparison with reverse deletion.}
On a spanning tree grown from $Q=\{r\}$, our scan is equivalent to
the reverse deletion of Archer et al.~\cite[proof of Lemma~4 in
the conference version]{abhk}. They examine edges in reverse merger
order and delete an edge if doing so separates two still-connected
roots. Every rejected edge passes this deletion test, since the paths
to roots inside its two merger components use only earlier edges.
There are $|R|-1$ rejections, one per merger of two rooted components.
There can be at most $|R|-1$ deletions, since each deletion
increases by one the number of components containing roots. Thus
the two procedures remove the same edges.

\paragraph{Running time.}
There are at most $|V|-1$ mergers and at most $|V|$ balance
exhaustions. Each exhaustion decreases the number of positive
balances, and a merger never increases it. Between events the rates
are constant. A scan of the edges and balances determines the next
event. The positive rates of load increase are one and two, so each
event at most doubles a common denominator for the data, time, balances
and loads. The elapsed time is at most $\sum_e c_e$, since some edge
gains load at rate at least one whenever time advances. Each balance
is at most $\beta(V)$. Thus the numbers have polynomial bit length
and growth uses a strongly polynomial number of arithmetic operations
and comparisons.
The scan and pruning need only polynomially many tests on sets and edges.

\section{The tree estimate}\label{sec:first}

We prove Lemma~\ref{lem:first} in two steps. The first is a statement
about copying edges of a single tree. The second uses a threshold on
the LP heights to decide where these copies are needed.

\subsection{Partial parity correction}\label{sec:partial}

Consider the \emph{first} growth, with arbitrary budgets $\beta$ and
$\beta_r=0$. Write $D$, $\lambda_C$ and $\Lambda$ for its forest,
active times and time sums.
The component of $r$ is always active, so $D$ is a spanning tree.
With $r$ as the only root, the scan accepts every edge. Pruning
leaves the tree $B$ on $K$ in Step~1 of Algorithm~\ref{alg:main}.
Lemma~\ref{lem:ordinary} gives
\[
                 c(B)+2\beta(\bar K)\le 2\Lambda(\{r\}).
\]
The next lemma shows how much to add to this bound when we prescribe
even degrees on part of the tree.

\Needspace{5\baselineskip}
\begin{lemma}[Partial parity correction]\label{lem:partial}
For every $U\subseteq K\setminus\{r\}$ one can find in polynomial time
a set $I\subseteq B$ such that $B+I$ has even degree
at every vertex of $U$ and
\begin{equation}\label{eq:partial}
 c(B)+c(I)+2\beta(\bar K)\ \le\ 2\Lambda(\{r\})+2\beta(U).
\end{equation}
\end{lemma}

Here $B+I$ gives a second copy to the edges in $I$. If $U=\varnothing$
we can take $I=\varnothing$. If $U=K\setminus\{r\}$, the depot must
also be even. Then every edge must be copied, since it is the only
tree edge across its fundamental cut. For intermediate $U$, parity is
unrestricted on $K\setminus U$. We use these vertices as destinations
for paths starting at odd vertices of $U$.

\begin{proof}
\emph{Choosing the copies.}
Keep $B$ fixed. Scan the same growth edges again, this time with
roots $K\setminus U$. We do not prune. From each vertex of
$U\cap\Odd(B)$ take its unique path of accepted edges to a root.
Both ends are in $K$, so the path lies in $B$. Indeed, $B$ already
connects them, and the path in $D$ is unique.

Let $I$ consist of the edges used an odd number of times by these
paths. Internal passages contribute even degree. No path ends in
$U$, and exactly the odd vertices of $B$ in $U$ start a path.
Reducing multiplicities modulo two therefore makes the degree in
$I$ agree in parity with that in $B$ throughout $U$. This gives
the required even degrees in $B+I$.

\smallskip
\noindent\emph{Counting the two forests together.}
Pause the growth between events. Apply~\eqref{eq:degrees} twice,
to $B$ with root $r$ and to $I$ with roots $K\setminus U$. In the
tree count, every summand $2-d_B(C)$ for an inactive incident
rootless part is nonpositive by pruning. In the copy count we
have no such guarantee. The only possible positive term is $+1$,
from a part $C$ such that
\[
    C\text{ is inactive},\qquad C\cap(K\setminus U)=\varnothing,
    \qquad d_I(C)=1 .
\]
Consider this \emph{same} part in the tree. Since $I\subseteq B$,
$C$ meets $K$. It avoids $r$ and is frozen, so pruning gives
$d_B(C)\ge2$. Moreover, $C\cap K\subseteq U$, and every vertex there
has even degree in $B+I$. Summing degrees in $C$ shows that
$d_B(C)+d_I(C)$ is even. Thus $d_B(C)$ is odd, and
\[
       d_B(C)\ge3,\qquad
       \underbrace{(2-d_B(C))}_{\le-1}
            +\underbrace{(2-d_I(C))}_{=+1}\ \le\ 0 .
\]
Each leaf that costs an extra unit in the copy count is therefore
offset by a branch at precisely the same part in the tree count
(Figure~\ref{fig:four}).

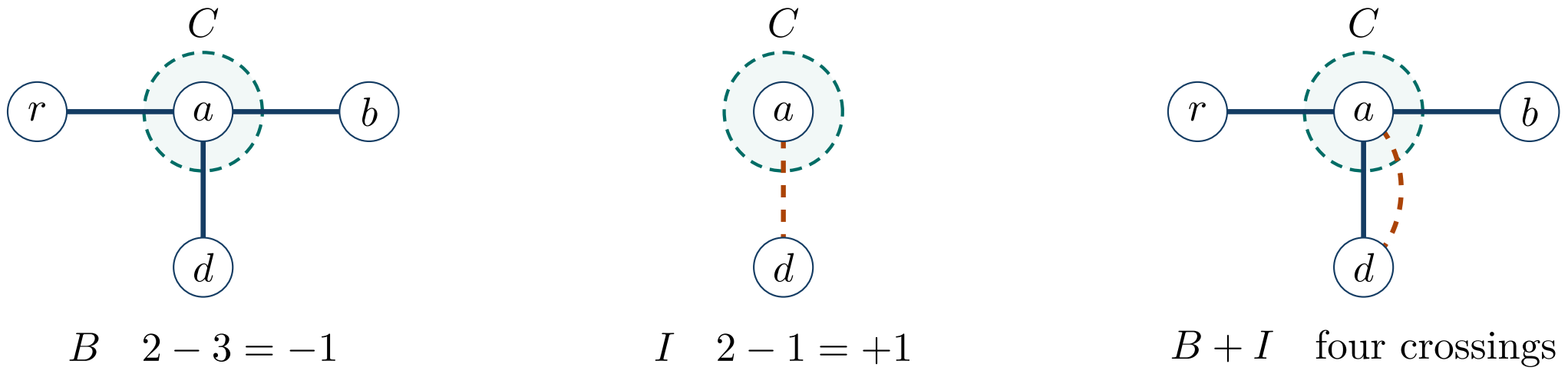
\begin{figure}[H]
\centering
\begin{tikzpicture}[x=1cm,y=1cm,every node/.style={font=\small},
  localv/.style={point,minimum size=5.1mm,inner sep=.3pt}]
\foreach \i/\desc in {0/{$B$\quad $2-3=-1$},1/{$I$\quad $2-1=+1$},2/{$B+I$\quad four crossings}}{
 \begin{scope}[xshift=\i*5cm]
  \draw[outline,fill=sea!5] (0,0) circle (.51);
  \node[anchor=south] at (0,.51) {$C$};
  \ifnum\i=1
    \draw[oldedge] (0,0)--(0,-1.34);
  \else
    \draw[treeedge] (-1.43,0)--(0,0)--(1.43,0) (0,0)--(0,-1.34);
    \node[localv] at (-1.43,0) {$r$};
    \node[localv] at (1.43,0) {$b$};
  \fi
  \ifnum\i=2
    \draw[oldedge] (0,0) to[bend left=56] (0,-1.34);
  \fi
  \node[localv] at (0,0) {$a$};
  \node[localv] at (0,-1.34) {$d$};
  \node at (0,-2.04) {\desc};
 \end{scope}}
\end{tikzpicture}
\caption{At the inactive part $C=\{a\}$ in Figure~\ref{fig:output},
the copy of $ad$ contributes one crossing. The tree contributes
three. In~\eqref{eq:degrees} the contribution $-1$ of the tree offsets
the contribution $+1$ of the copy.}
\label{fig:four}
\end{figure}

\smallskip
\noindent\emph{Bounding the active time counted twice.}
It remains to add the first terms on the right of~\eqref{eq:degrees}.
An incident part in either count meets $K$. For the tree we allow
two per active part meeting $K$ and missing $r$. For the copies we
allow two more only when the part also misses $K\setminus U$.
Integrating the two counts together and using~\eqref{eq:load} gives
\[
 c(B)+c(I)\ \le\
  2\underbrace{\bigl(\Lambda(\{r\})-\Lambda(K)\bigr)}
      _{\text{time meeting }K\text{ and missing }r}
  +2\underbrace{\bigl(\Lambda(K\setminus U)-\Lambda(K)\bigr)}
      _{\text{time meeting }K\text{ only in }U}.
\]
By Lemma~\ref{lem:prune}(c) for the original pruning,
$\Lambda(K)=\beta(\bar K)$. By~\eqref{eq:time},
$\Lambda(K\setminus U)\le\beta(\bar K)+\beta(U)$. Thus the second
difference is at most $\beta(U)$, proving~\eqref{eq:partial}.
\end{proof}

\paragraph{Why the choice of copies matters.}
In Figure~\ref{fig:output}, take $\beta_v=3\pi_v/8$ and $U=\{a\}$.
The tree costs $16$, and we verify below that~\eqref{eq:partial}
allows $17$ for the tree and the copies together. The scan connects
$a$ to $d$ first, so $I=\{ad\}$ uses exactly the one unit left.
Copying $ra$ would also fix parity at $a$, but $16+5>17$.
Even for the right choice of $I$, a separate bound $c(I)\le2\beta(U)$
would be false since $\beta_a=0$.

To check the bound, follow the first growth. The singleton
$\{a\}$ is inactive from the start. The edges $ad,bc$ enter $D$ at
times $1,5/2$, respectively, and $ra,ab$ both enter at time $3$.
The singleton $\{a\}$ survives because it has three exits.
Outside $K$, the edge $qv$ enters at time $1/2$. The sets $\{q,v\}$,
$\{p\}$ and $\{w\}$ exhaust their budgets at times $13/4$, $3$ and
$3/4$, respectively. They later attach to the base by $qc$, $pr$ and
$wc$, respectively. Each has a single exit, so pruning deletes all
three sets. Their budgets total $15/2$. The active times of $\{d\}$ and
$\{a,d\}$ sum to $3$, and those of $\{b\},\{c\},\{b,c\}$ sum to
$5/2+5/2+1/2$. Hence $\Lambda(\{r\})=15/2+3+11/2=16$, giving
$2\Lambda(\{r\})-2\beta(\bar K)+2\beta(U)=2(16-15/2)=17$.

\Needspace{10\baselineskip}
\subsection{One threshold for growth and parity}\label{sec:threshold}

We now compare the tree with the LP.

\LemFirst*

Choose $t$ uniformly in $(0,1]$. Call $v$ \emph{low} if $y_v<t$
and \emph{high} otherwise. The probability that a set $C$ is entirely
low is $1-y_{\max}(C)$. Algorithm~\ref{alg:main} needs neither $t$ nor the heights.

\paragraph{Bounding active time.}
The following observation applies to \emph{either} growth and to
arbitrary heights in $[0,1]$. For a run with base $Q$ and budgets
$\beta$, take $R_t=Q\cup\{v:y_v\ge t\}$. The sets counted in
$\Lambda(R_t)$ are precisely the entirely low growth sets disjoint
from $Q$. Taking expectations in~\eqref{eq:time} gives
\begin{equation}\label{eq:weighted}
 \sum_{C:\,C\cap Q=\varnothing}\lambda_C(1-y_{\max}(C))
 =\mathbb E_t\Lambda(R_t)
 \ \le\ \mathbb E_t\beta(\overline{R_t})
 =\sum_{v\notin Q}(1-y_v)\beta_v .
\end{equation}

\begin{proof}[Proof of Lemma~\ref{lem:first}]
Fix a feasible $(x,y)$ of~\eqref{eq:lp}. In the first growth,
the LP length covers the complementary fraction of the active time.
Indeed, by~\eqref{eq:load} and the cut constraints,
\[
 L\ \ge\ \sum_{C:\,r\notin C}\lambda_C d_x(C)
    \ \ge\ 2\sum_{C:\,r\notin C}\lambda_C y_{\max}(C).
\]
Adding twice~\eqref{eq:weighted} with $Q=\{r\}$ gives
\begin{equation}\label{eq:timeLP}
 2\Lambda(\{r\})\ \le\ L+2\sum_{v\in V}(1-y_v)\beta_v .
\end{equation}

\emph{Completing half the LP vector.}
Apply Lemma~\ref{lem:partial} to the low vertices of the tree,
$U_t=\{v\in K:y_v<t\}$. This set avoids $r$ since $y_r=1$.
The time bound used all high vertices as roots. For the paths of
copies we use only the high vertices \emph{in the tree}, namely
$K\setminus U_t=K\cap R_t$. Let $I_t$ be the resulting copies and
put $u=\mathbb E_t[\chi^{I_t}]$, where $\chi^{I_t}$ is the incidence
vector of $I_t$.
The idea of a threshold for repairing parity comes from
Li~\cite[Section~3]{li}. Li prunes the tree further at the threshold
and connects each low odd vertex of the resulting subtree to a
nearest high vertex in $V$. We keep $B$ fixed and use its merger
order to select paths within $B$.

Take any $T$-odd cut, $T=\Odd(B)$, and let $S$ be its shore avoiding
$r$. Then $d_B(S)$ is odd. Whenever $t>y_{\max}(S)$, all vertices
of $S\cap K$ lie in $U_t$. Hence $d_{B+I_t}(S)$ is even, so $I_t$
crosses the cut at least once. It follows that
\[
 d_{x/2+u}(S)
 =\underbrace{\tfrac12 d_x(S)}_{\ge\,y_{\max}(S)}
  +\underbrace{\mathbb E_t d_{I_t}(S)}_{\ge\,1-y_{\max}(S)}
 \ \ge\ 1 .
\]
For instance, if the largest height in $S$ is $0.7$, half the LP
supplies at least $0.7$, and the copies must cross the cut for the
top $30\%$ of thresholds. Thus $x/2+u$ is a fractional $T$-join.

Finally, each $v\in K$ belongs to $U_t$ with probability $1-y_v$.
Averaging~\eqref{eq:partial} and applying~\eqref{eq:timeLP} yields
\[
 \begin{aligned}
 c(B)+c(u)+2\beta(\bar K)
   &\le 2\Lambda(\{r\})+2\sum_{v\in K}(1-y_v)\beta_v\\
   &\le L+2\sum_{v\in V}(1-y_v)\beta_v+2\sum_{v\in K}(1-y_v)\beta_v .
 \end{aligned}
\]
This is~\eqref{eq:first}. The tree was constructed in polynomial time
before $(x,y)$ was fixed. All averages are finite
weighted sums, since $U_t$ and hence $I_t$ are constant between
consecutive heights.
\end{proof}

\section{Discounted joins}\label{sec:price}

We now isolate the property of growth that lets us preserve discounts
when correcting parity. Within each region, edges of reduced length
zero connect all its vertices. This lets us restore a passage through
a contracted region at no cost in length. We state the result
independently of growth.

\Needspace{8\baselineskip}
Let $G=(V,E)$ be a connected graph with an even set $T\subseteq V$
and rational lengths $\ell_e\ge0$. In Section~\ref{sec:second} these
will be the reduced lengths. Recall that a fractional $T$-join is a vector
$z\ge0$ with $d_z(S)\ge1$ whenever $|S\cap T|$ is odd.
Let $\mathcal L$ be a laminar family of nonempty subsets of
$V\setminus T$, called \emph{regions}, with rational tolls
$\lambda_C\ge0$. Write $[a]_+=\max\{a,0\}$ and
\begin{equation}\label{eq:phi}
 \Phi(w)=\ell(w)+\sum_{C\in\mathcal L}\lambda_C\,[d_w(C)-2]_+ .
\end{equation}
Since a region avoids $T$, a $T$-join crosses its boundary an even
number of times. The identity $[d-2]_+=d-\min\{d,2\}$ explains the
name \emph{discounted joins}. Charging $\lambda_C$ for each crossing
beyond the second is equivalent to adding $\lambda_C$ to the length
of every edge of $\delta(C)$ and discounting the first passage through
$C$ by $2\lambda_C$, as in Section~\ref{sec:overview-second}.
A region $C$ has a \emph{free interior} if the edges of length
$\ell_e=0$ with both ends in $C$ connect $C$.

\begin{theorem}[Discounted joins]\label{thm:pricing}
If every region has a free interior, then
\[
  \min_{z\text{ fractional }T\text{-join}}\Phi(z)
  =\min_{J\text{ a }T\text{-join}}\Phi(J).
\]
A minimizing $T$-join that is a forest can be found in polynomial time.
\end{theorem}

We first prove a stronger statement that controls the use of each edge
outside a forest of zero-length edges and the excess crossings of
each region separately. Section~\ref{sec:priceproof} then gives the
algorithm. Appendix~\ref{sec:freeint} shows why the hypothesis on the
interiors is needed.

\subsection{An integral polyhedron}\label{sec:capacities}

Assume that every region has a free interior. Fix a forest $D$ of
zero-length edges such that $D[C]$ is a tree for every region $C$.
We call $D$ the \emph{free forest}. To construct it,
process the regions from smallest to largest, extending the forest
already built inside each region to a spanning tree there. Laminarity
and the free interiors make this possible. Write $E'=E\setminus D$.

An edge of $D$ may be needed to connect two crossings of a region even
when the fractional join assigns it value zero. We therefore specify
edge capacities $a_e$ only on $E'$. For each region $C$, let $\sigma_C$
be its \emph{allowance} for crossings beyond the first two. Define
\begin{equation}\label{eq:capacity}
 \mathcal Q=\left\{(a,\sigma)\ge0\ \middle|\
 \begin{array}{l}
  \text{some fractional $T$-join $z$ satisfies }z_{E'}\le a\\
  \text{and }d_z(C)\le2+\sigma_C\text{ for all }C\in\mathcal L
 \end{array}\right\}.
\end{equation}
The set $\mathcal Q$ is the projection of a polyhedron in
$(a,\sigma,z)$ and is therefore a polyhedron. Increasing a capacity
or an allowance preserves the witness $z$, so $\mathcal Q$ is upward
closed. Since $G$ is connected and $T$ is even, a $T$-join exists.
Thus $\mathcal Q$ is nonempty, and it has vertices since it lies
in the nonnegative orthant.

\begin{proposition}\label{prop:capacities}
Each vertex of $\mathcal Q$ is
$\bigl(\chi^J_{E'},([d_J(C)-2]_+)_{C\in\mathcal L}\bigr)$
for a $T$-join forest~$J$.
\end{proposition}
\begin{figure}[!t]
\centering
\begin{tikzpicture}[x=.85cm,y=1cm,line cap=round,every node/.style={font=\small},
  fracedge/.style={draw=navy,line width=1.05pt,densely dashed},
  fraclab/.style={inner sep=1pt,font=\footnotesize},
  ring/.style={outline,fill=sea!5,rounded corners=8pt}]
 \foreach \i/\panel in {0/{Fractional join},1/{Prescribed degree $b_X=2$},2/{Restored passage}}{
 \begin{scope}[xshift=\i*4.8cm]
  \coordinate (s) at (-2.23,0);
  \coordinate (t) at (2.23,0);
  \ifnum\i<2
   \draw[fracedge] (s) .. controls (-1.63,-1.57) and (1.63,-1.57) .. (t)
     node[fraclab,midway,below=2pt] {$1/4$};
  \fi
  \ifnum\i=1
   \node[point,minimum size=7.6mm] (X) at (0,0) {$X$};
   \draw[fracedge] (s)--node[fraclab,above=3pt] {$3/4$}(X)
     (t)--node[fraclab,above=3pt] {$3/4$}(X);
   \draw[fracedge] (X.135) .. controls (-1.22,1.59) and (1.22,1.59) .. (X.45);
   \node[fraclab] at (0,.78) {$1/4$};
  \else
   \path[ring] (-1.42,-.57) rectangle (1.42,.84);
   \path[ring,fill=sea!13] (-.64,-.33) rectangle (.64,.59);
   \node at (-1.08,.46) {$X$};
   \node at (0,.32) {$C$};
   \foreach \j/\pos in {1/-1.11,2/-.37,3/.37,4/1.11}
     \coordinate (p\j) at (\pos,0);
   \ifnum\i=0
     \draw[fracedge] (s)--(t);
     \node[fraclab,above=6pt] at (-1.94,0) {$3/4$};
     \node[fraclab,above=6pt] at (1.94,0) {$3/4$};
   \else
     \draw[treeedge] (s)--(p1) (p4)--(t);
     \draw[sea,ultra thick] (p1)--(p2)--(p3)--(p4);
     \node at (0,-1.1) {$d_J(X)=d_J(C)=2$};
   \fi
   \foreach \j in {1,...,4} \node[dot,inner sep=1.6pt] at (p\j){};
  \fi
  \foreach \term in {s,t}
    \node[point,minimum size=4.8mm,inner sep=1pt] at (\term) {$\term$};
  \node[font=\small] at (0,-1.94) {\panel};
 \end{scope}}
\end{tikzpicture}
\caption{The construction in Proposition~\ref{prop:capacities} before
using extremality. Take $T=\{s,t\}$, $\mathcal L=\{C,X\}$ and both
allowances zero. The fractional join puts $3/4$ on each edge of the
path through $X$ and $1/4$ on $st$. After contraction, $b_s=b_t=1$
and the loop at $X$ carries $(2-3/2)/2=1/4$. With probability $1/4$
the matching uses $st$ and the loop. With probability $3/4$ it uses
$sX$ and $Xt$. Restoring the path in $D[X]$ then gives a passage
that crosses the nested set $C$ twice.}
\label{fig:block}
\end{figure}
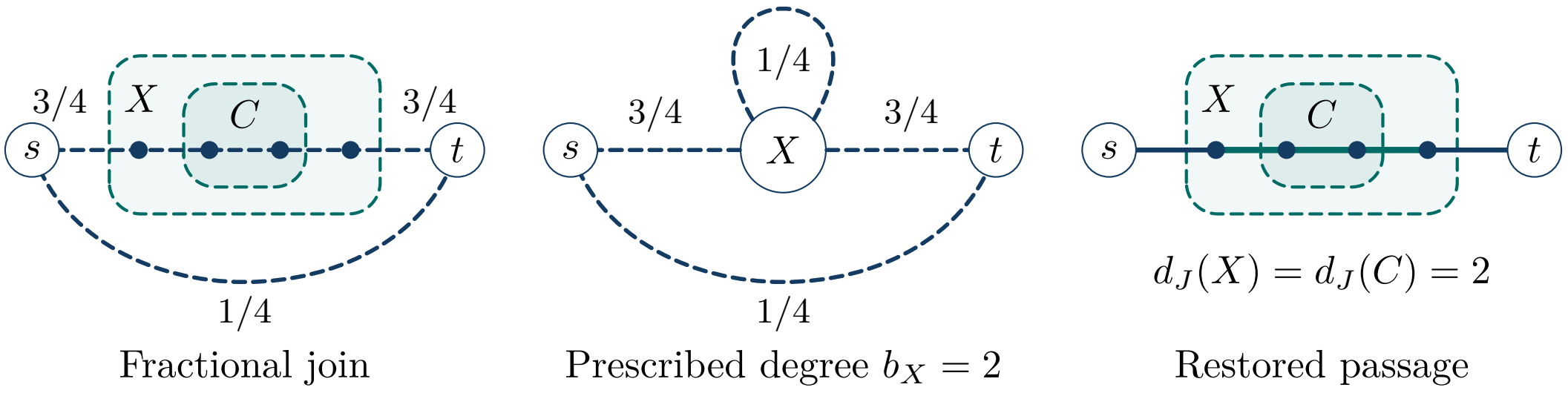

\begin{proof}
Start with any $(a,\sigma)\in\mathcal Q$ and a witness $z$. We will
construct a random $T$-join forest $J$ that respects the capacities
and crossing bounds in expectation. For every region $C$ with
$\sigma_C=0$ we will ensure $d_J(C)\le2$ in \emph{every} outcome.
When $(a,\sigma)$ is a vertex, these guarantees will force every
outcome to attain it exactly.

\paragraph{Contract and complete the degrees.}
Among the regions with $\sigma_X=0$, contract the inclusion-maximal
ones. These \emph{blocks} are disjoint by laminarity. Figure~\ref{fig:block}
illustrates the construction for one block. Discard internal edges and
keep the identity of every surviving edge. Prescribe degree $b_X=2$
at each block, which is possible since $d_z(X)\le2$. At every other
vertex $v$ prescribe an integer degree $b_v$ at least its current
fractional degree, odd precisely when $v\in T$. Add a loop at each
vertex of this auxiliary graph and put half its degree deficit on the
loop. A loop contributes twice to the degree and crosses no cut.
This use of loops to enforce parity goes back to Edmonds and
Johnson~\cite[Section~3]{ej}. For the analogous construction with
unit edge capacities see~\cite[proof of Theorem~A.5]{gst}.

The resulting vector has degrees $b$. Since the blocks avoid $T$,
exactly the $|T|$ terminals have odd prescribed degree, so the sum of
the prescribed degrees is even. Each cut with $\sum_{v\in S}b_v$ odd
lifts to a $T$-odd cut of the same value, hence of value at least one.
The perfect $b$-matching polytope theorem now gives a convex
combination of perfect $b$-matchings, that is, nonnegative integral
edge multiplicities with degrees $b$. Edmonds announced the
$b$-matching inequalities in~\cite[Section~8]{matching}. We use the
version counting loops twice in the degree equations~\cite[Section~31.1
and Corollary~31.2a]{schrijver}.

\paragraph{Restore the blocks.}
Choose a matching according to this combination, delete its loops and
restore the original ends of its edges. A block $X$ has zero or two
ends. In the latter case join the ends by their path in $D[X]$, possibly
empty. This restores parity. For every region $C\subseteq X$ the path
meets $D[C]$ in a single subpath or misses it. Thus the passage,
including its two external edges, crosses $C$ at most twice.

Delete cycles, including pairs of copies of an edge, to obtain a
$T$-join forest $J$. Each edge $e$ retained by the contraction has
expected multiplicity $z_e$ in the random $b$-matching. We added only
edges of $D$ internal to blocks. A region contained in no block is
disjoint from or contains each block, so its cut gained no edges.
Together with the bound of two crossings for regions inside blocks,
this gives
\begin{equation}\label{eq:lifted}
 \mathbb E[\chi^J_{E'}]\le a,\qquad
 \mathbb E[d_J(C)]\le2+\sigma_C,\qquad
 d_J(C)\le2\ \text{whenever }\sigma_C=0 .
\end{equation}

\paragraph{Use extremality.}
Now suppose that $\xi=(a,\sigma)$ is a vertex of $\mathcal Q$.
No distinct point of $\mathcal Q$ lies below $\xi$ coordinatewise.
Indeed, if $\xi'\in\mathcal Q$ and $\xi'\le\xi$, then
$2\xi-\xi'\in\mathcal Q$ by upward closure, and $\xi$ is the midpoint
of these two points. Thus we cannot decrease any capacity or allowance
while keeping $z$ as a witness, so
\[
  z_{E'}=a,\qquad [d_z(C)-2]_+=\sigma_C
  \quad\text{for every } C\in\mathcal L.
\]

The mean crossing bound in~\eqref{eq:lifted} need not by itself
bound the mean excess $[d_J(C)-2]_+$. We use it only along a short
segment from $z$ toward each forest. For every outcome $J$, put
\[
 w^J=(1-\theta)z+\theta\chi^J,\qquad
 \xi^J=\bigl(w^J_{E'},([d_{w^J}(C)-2]_+)_{C\in\mathcal L}\bigr).
\]
Choose a common $0<\theta<1$ so small that $(1-\theta)d_z(C)>2$
whenever $\sigma_C>0$. This is possible since there are finitely many
regions and $d_z(C)=2+\sigma_C$ for each such $C$.
Each $w^J$ is a fractional $T$-join, so $\xi^J\in\mathcal Q$.

If $\sigma_C=0$, then $d_z(C)\le2$ and~\eqref{eq:lifted} gives
$d_J(C)\le2$ in every outcome, so the excess stays zero. If
$\sigma_C>0$, then $d_{w^J}(C)>2$ in every outcome, hence
\[
 \mathbb E\bigl([d_{w^J}(C)-2]_+\bigr)
   =(1-\theta)\sigma_C+\theta\bigl(\mathbb E[d_J(C)]-2\bigr)
   \le \sigma_C .
\]
Together with the edge bounds in~\eqref{eq:lifted}, this gives
$\mathbb E[\xi^J]\le\xi$. The mean belongs to $\mathcal Q$, so it
equals $\xi$ by minimality. Extremality forces $\xi^J=\xi$ for every
outcome of positive probability. Since $\theta>0$, the edge coordinates
give $\chi^J_{E'}=a$. For each $C$ with $\sigma_C>0$, equality of the
excesses gives $d_J(C)=d_z(C)$. Thus $J$ realizes every capacity and
allowance as claimed.
\end{proof}

The recession cone of $\mathcal Q$ is the nonnegative orthant.
Thus each point dominates a convex combination of the forest vectors
in Proposition~\ref{prop:capacities}. Applying this to
$(z_{E'},([d_z(C)-2]_+)_{C\in\mathcal L})$ bounds the expected use of
each edge in $E'$ and the expected excess of each region simultaneously.
Since $\ell$ vanishes on $D$, some forest costs at most $\Phi(z)$,
even for real $z$. Conversely, the incidence vector of every $T$-join
satisfies all odd-cut constraints. This proves the equality in
Theorem~\ref{thm:pricing}.

\subsection{Computing an optimal forest}\label{sec:priceproof}

It suffices to compute the minimum \emph{value} once, with a
tie-breaking rule. Clear denominators and let $\Phi$ denote the
objective with these integral weights. Write $h=|E'|$ and index the
edges of $E'$ as $e_i$ for $0\le i<h$. Multiply all lengths and tolls
by $2^h$, then add $2^i$ to the length of $e_i$. This keeps $D$ free.
The new objective of a forest $J$ is
\begin{equation}\label{eq:encodejoin}
 2^h\Phi(J)+\sum_{i:\,e_i\in J}2^i .
\end{equation}
By Proposition~\ref{prop:capacities} there is a minimizing $T$-join
forest $J^*$ for the new weights. Since the second term
in~\eqref{eq:encodejoin} is less than $2^h$, $J^*$ also minimizes the
original objective, and the low $h$ bits of the minimum specify
$J^*\cap E'$. At a leaf of $D$, parity forces the only undecided
incident edge. Removing leaves successively therefore recovers
$J^*\cap D$ uniquely, so we obtain the forest $J^*$ itself.

For the value computation, with $m=|E|$ and the new weights, solve
\begin{equation}\label{eq:joinlp}
 \renewcommand{\arraystretch}{1.25}
 \begin{array}{@{}l@{\quad}l@{\qquad}l@{}}
 \min & \multicolumn{2}{@{}l@{}}{\displaystyle\ell(z)+
   \sum_{C\in\mathcal L}\lambda_C\sigma_C}\\[2pt]
 \text{s.t.} & d_z(S)\ge1 & \text{for all } S\subseteq V
   \text{ with } |S\cap T|\text{ odd},\\
 & d_z(C)\le2+\sigma_C & \text{for all } C\in\mathcal L,\\
 & \multicolumn{2}{@{}l@{}}{0\le z\le1,\quad 0\le\sigma\le m.}
 \end{array}
\end{equation}
Clipping $z$ at one preserves all odd-cut constraints and cannot
increase the cost. We may then take $\sigma_C=[d_z(C)-2]_+\le m$.
Thus the LP has the desired minimum value even though its own vertices
can be fractional (Appendix~\ref{sec:freeint}).

For separation, first check the variable bounds and the region
inequalities in~\eqref{eq:joinlp}. If they hold, the capacities $z$
are nonnegative. Compute a Gomory--Hu tree for these capacities and
test its $T$-odd fundamental cuts~\cite{gh,pr}. The tree edges with
a $T$-odd fundamental cut form a $T$-join of the tree, by parity at each
vertex. Thus every $T$-odd cut separates the ends of one of these edges,
whose fundamental cut has no greater capacity. If $T=\varnothing$
there are no odd-cut constraints. The equivalence of separation and
optimization~\cite{gls} gives the exact value in polynomial time.
This proves Theorem~\ref{thm:pricing}.

Appendix~\ref{sec:combjoin} computes the same value using ordinary
minimum-length joins and arithmetic only. If a fractional join is
already given and we only need to match its cost,
Proposition~\ref{prop:round} uses at most $|\mathcal L|+1$ matching
computations.

\section{The prize-earning parity correction}\label{sec:second}

This section proves Lemma~\ref{lem:second}, which we restate.

\LemSecond*

Throughout this section, $D$, $\lambda_C$ and $\Lambda$ refer only
to the \emph{second} growth. Run it with base $K$, never active, and
budgets $\gamma_v=\pi_v/4$ for $v\notin K$, zero on $K$.
The growth sets $C$ of positive active time form a laminar family
$\mathcal L$ of regions disjoint from $K$, hence also from $T$.

We derive the discount by first bounding the attachment cost for an
arbitrary join forest.

\subsection{Attachments for a given join}\label{sec:attach}

Take any $T$-join forest $J$. Every component of $J$ with an edge has
a leaf in $T\subseteq K$, so $J$ connects each vertex of $V(J)$ to $K$.
Prune $D$ with roots $R=K\cup V(J)$. Let $F$ be the surviving edges
and $W$ the surviving vertices, including isolated roots. By
Lemma~\ref{lem:prune}(a) every vertex of $W$ has a path in $F$ to
a root. Thus $M=J+2F$ has odd set $T$, and every component of $M$
with an edge meets $K$. Also $W=K\cup V(M)$, since each surviving
vertex outside $R$ is incident to $F$.

Double the rooted forest bound~\eqref{eq:ordinary} for $F$. Since
$4\gamma(\bar W)=\pi(\bar W)$, we get
\begin{equation}\label{eq:attachments}
             2c(F)+\pi(\bar W)\ \le\ 4\Lambda(R).
\end{equation}
This explains the quarter budget. It also shows how much we gain in
the bound when the join provides new roots.

For a region $C\in\mathcal L$, meeting $R$ is equivalent to being
crossed by $J$. Indeed, a vertex of $C\cap R$ belongs to $V(J)$ and
has a path in $J$ to $K$, which is outside $C$. Conversely, an edge
crossing $\delta(C)$ has an end in $C$. The total active time of
regions reached by $J$ is therefore
\[
  \Lambda(K)-\Lambda(R)
       =\sum_{C\in\mathcal L:\,d_J(C)>0}\lambda_C .
\]
Each unit of this time reduces the attachment bound by four. Since
$J$ crosses each such cut at least twice, its length includes at least
two units of load for this unit of time. We credit these two units to
the join. This leaves nonnegative reduced lengths, as needed for
Theorem~\ref{thm:pricing}.

\subsection{Choosing the join}\label{sec:joinstep}

Give region $C$ toll $\lambda_C$ and use reduced lengths
\[
  \ell_e=c_e-\sum_{C\in\mathcal L:\,e\in\delta(C)}\lambda_C .
\]
By~\eqref{eq:load}, all reduced lengths are nonnegative and every
growth edge has reduced length zero. Each $C\in\mathcal L$ formed
by mergers of singletons along edges inside $C$, since $C$ avoids
the base. Thus $D[C]$ is a tree and $C$ has a free interior.

In these lengths, the objective of~\eqref{eq:phi} becomes
\[
 \Phi(w)=\ell(w)+\sum_{C\in\mathcal L}\lambda_C[d_w(C)-2]_+
        =c(w)-\sum_{C\in\mathcal L}\lambda_C\min\{d_w(C),2\},
          \qquad w\ge0 .
\]
For a $T$-join, all these cut degrees are even. Thus the right side
is exactly the objective in Step~3 of Algorithm~\ref{alg:main}.
For a join forest $J$, restoring the discounts gives
\begin{equation}\label{eq:hit}
                 c(J)=\Phi(J)+2\bigl(\Lambda(K)-\Lambda(R)\bigr).
\end{equation}

\begin{proof}[Proof of Lemma~\ref{lem:second}]
Use Theorem~\ref{thm:pricing} to find a minimizing $T$-join forest
$J$. It satisfies $\Phi(J)\le\Phi(z)$ for every fractional $T$-join
$z$, including those with irrational entries. Construct $R,F,W,M$
as in Section~\ref{sec:attach}. Growth, optimization and pruning all
take polynomial time.

Fix any $y,z$ as in the lemma. Combining~\eqref{eq:attachments}
and~\eqref{eq:hit} gives
\[
 \begin{aligned}
 c(M)+\pi(\bar W)
     &\le \Phi(J)+2\bigl(\Lambda(K)-\Lambda(R)\bigr)+4\Lambda(R)\\
     &=\Phi(J)+2\Lambda(K)+2\Lambda(R)\\
     &\le\Phi(z)+4\Lambda(K).
 \end{aligned}
\]
The two units restored for a region reached by $J$ come from the
four already removed from the attachment bound.

Every $C\in\mathcal L$ lies outside $K$, so
$\min\{d_z(C),2\}\ge y_{\max}(C)$. Since
$\Lambda(K)=\sum_{C\in\mathcal L}\lambda_C$, we obtain
\[
 \begin{aligned}
 \Phi(z)+4\Lambda(K)
    &\le c(z)+3\Lambda(K)
          +\sum_{C\in\mathcal L}\lambda_C(1-y_{\max}(C))\\
    &\le c(z)+3\gamma(\bar K)+\sum_{v\notin K}(1-y_v)\gamma_v\\
    &= c(z)+\tfrac34\pi(\bar K)+\tfrac14P(\bar K).
 \end{aligned}
\]
The second inequality uses~\eqref{eq:time} and the threshold
bound~\eqref{eq:weighted}, both for this growth with budgets $\gamma$.
This proves~\eqref{eq:second}.
\end{proof}

\paragraph{The detour in Figure~\ref{fig:output}.}
The singleton $\{p\}$ grows for two units and $\{w\}$ for half a unit.
The singletons $\{q\},\{v\}$ grow for half a unit each, merge along
$qv$, and $\{q,v\}$ grows for another $3/2$ units. Thus $\Lambda(K)=5$.

A join forest must use $ad$ and omit $qv,cw$ by parity at $d,v,w$.
It has two choices for the remaining path from $r$ to $c$. The
tree path costs $15$. The path through $p,q$ earns discounts $4,1,3$
on $\{p\},\{q\},\{q,v\}$, respectively. Its discounted cost is $21-8=13$.
Including $ad$, the two joins cost $16$ and $14$ after discounts,
so the algorithm takes the detour. Now $q$ is a root. The singleton
$\{v\}$ exhausted its budget just as $qv$ became tight, so it was
never frozen. The edge $qv$ survives pruning, and only $w$ is omitted.
The two regions still without a root are $\{v\}$ and $\{w\}$, each
with half a unit of time. Thus~\eqref{eq:attachments} holds with
equality, $2\cdot1+2=4\cdot1$. The walk costs $16+22+2+2=42$.
The region $\{q,v\}$ helped select the detour, while the smaller
region $\{v\}$ accounts for the attachment.

\subsection{The budget fractions and tightness}\label{sec:tight}

If we bound the penalty coefficient separately at every vertex using
the two estimates above, the constant budget fractions $3/8$ and
$1/4$ are forced. To see this, take budgets $\rho\pi_v$ and $\nu\pi_v$
outside the respective bases, with $\rho,\nu\ge0$. At a tree vertex,
\eqref{eq:first} gives the coefficient $4\rho(1-y_v)$ on $\pi_v$.
The target $\tfrac32(1-y_v)$ requires $\rho\le3/8$.

Outside the tree, moving $2\beta(\bar K)$ to the right
in~\eqref{eq:first} gives $-2\rho y_v$. For the second growth,
the doubled forest bound now gives
\[
           2c(F)+4\nu\pi(\bar W)\le4\Lambda(R).
\]
To cover the full penalties we may add $[1-4\nu]_+\pi(\bar K)$ to
the right, since $\bar W\subseteq\bar K$. Repeating the proof with
$\gamma_v=\nu\pi_v$ gives the coefficient
$3\nu+\nu(1-y_v)+[1-4\nu]_+=\max\{4\nu,1\}-\nu y_v$
in the second estimate, also for $\nu=0$. The combined coefficient
$\max\{4\nu,1\}-(\nu+2\rho)y_v$ must be nonpositive at $y_v=1$.
Thus $\max\{4\nu,1\}\le\nu+2\rho\le\nu+3/4$. The two inequalities
$1\le\nu+3/4$ and $4\nu\le\nu+3/4$ force $\nu=1/4$, and then
$1\le1/4+2\rho$ forces $\rho=3/8$.

The algorithm can attain the ratio $3/2$. Take a single edge $rv$ of
length $3\pi_v/4$ with $\pi_v>0$. In the first growth, both ends grow,
and the edge enters the growth forest at time $3\pi_v/8$, exactly when $v$ exhausts
its budget. The singleton $\{v\}$ is not frozen, so the tree consists
of the edge, $T=\{r,v\}$, and the parity correction uses the edge again.
The walk costs $3\pi_v/2$, whereas staying at $r$ costs $\pi_v$. The
latter is also the optimum of~\eqref{eq:lp}, since the cut constraint
at $v$ requires $x_{rv}\ge2y_v$, so that every feasible solution costs
at least $\tfrac32 y_v\pi_v+(1-y_v)\pi_v\ge\pi_v$.

\subsection{The instance of Figure~\ref{fig:detour}}\label{sec:example}

In the first growth, the budgets of the vertices $6,\dots,9$ are
$3\cdot25/8=75/8$, and those of $1,\dots,5$ are $3\cdot39/8=117/8$.
The vertices $6,\dots,9$ become inactive at time $75/8$. The first
mergers occur at time $19/2$, when the edges of the path $0,1,\dots,5$
enter the growth forest and this path joins the base component. The
growth adds $\{5,6\}$ and $\{9,0\}$ at time $77/8$, then $\{6,7\}$
and $\{8,9\}$ at time $79/8$. The load on $\{7,8\}$ stays at
$2\cdot(75/8)=75/4<19$ from the time both endpoints become inactive
until they join the base. Every chord has length at least $37>2\cdot79/8$.
The singletons $\{6\},\dots,\{9\}$ are frozen. Pruning deletes them
from the tips, leaving the upper path as
the tree. In the second growth, the base $\{0,\dots,5\}$ is never
active, and each of the vertices $6,\dots,9$ is active for $25/4$ units
of time without any merger.

Every $T$-join forest for $T=\{0,5\}$ consists of a simple path from
$0$ to $5$, apart from isolated vertices. Indeed, each nontrivial tree
has at least two leaves, all leaves lie in $T$, and a tree with just two
leaves is a path. If the path visits $k$ of the vertices $6,\dots,9$,
it has at least $k+1$ edges. The cyclic distances of its edges sum
to at least five, so its
length is at least $90+(k+1)$. By~\eqref{eq:hit}, its discounted cost
is at least $91+k-2\cdot\tfrac{25}{4}k=91-\tfrac{23}2k$. The lower path
attains the minimum $45$ at $k=4$, and only this path does so, since
equality requires $k=4$, five edges and cyclic distance five. Together
the two paths visit every vertex, so no attachment is needed. The walk
follows the perimeter and costs $190$.

The LP optimum is also $190$. Every edge has length at least $19$,
and the singleton cuts give $x(\delta(i))\ge 2y_i$ for $1\le i\le9$.
At the depot we use $S=V\setminus\{0\}$ and $v=1$ to get
$x(\delta(0))\ge 2y_1$. Summing the ten bounds gives
\[
  L\ge 19x(E)=\frac{19}{2}\sum_{i=0}^{9}x(\delta(i))
    \ge 19\biggl(y_1+\sum_{i=1}^{9}y_i\biggr).
\]
Since $38\le\pi_1$ and $19\le\pi_i$ for $2\le i\le9$, adding $P$ gives
$L+P\ge 19\cdot10=190$.

\Needspace{9\baselineskip}
\section{Below three halves}\label{sec:strict}

This section proves Theorem~\ref{thm:strict}, which we restate.

\ThmStrict*

In~\eqref{eq:slack} the coefficient of $\pi_v$ outside the tree is
only $1-y_v$, leaving $\tfrac12(1-y_v)\pi_v$ unused. Lowering the first
budget of $v$ reduces its coefficient if $v$ ends up in the tree and
uses part of this slack otherwise. We need the saving only for the
vertices that a tour through the vertices of large height might miss,
and one budget fraction suffices for all of them.

We use the parsimonious property of Goemans and
Bertsimas~\cite[Theorem~1]{gb}, as in the threshold rounding of
Bienstock et al.~\cite[Lemma~2.2]{bgsw}. In a complete graph with
metric lengths and root $r$, prescribe a rational requirement $a_v\ge0$
for each pair $rv$ with $v\ne r$ and zero for all other pairs. Consider the cut relaxation
$\min c(x)$ subject to $x\ge0$ and $x(\delta(S))\ge\max_{v\in S}a_v$
for all nonempty $S\subseteq V\setminus\{r\}$. Then adding the degree
constraints $x(\delta(v))=a_v$ for $v\ne r$ and
$x(\delta(r))=\max_{v\ne r}a_v$ does not change its optimum (with
$\max\varnothing=0$). For rational requirements one can equivalently
clear denominators and scale the solutions back.

\begin{proof}[Proof of Theorem~\ref{thm:strict}]
Compute a rational optimal solution $(x,y)$ of~\eqref{eq:lp} (see
Section~\ref{sec:model}), and put
\[
  \eta=\varepsilon/2,\qquad g_v=1-y_v,\qquad
  H=\{v:g_v\le\eta\},\qquad P_{\mathrm{low}}=\sum_{v\notin H}g_v\pi_v .
\]
Then $r\in H$ and $0\le P_{\mathrm{low}}\le P$. We construct two walks and
return the cheaper one.

\emph{First walk: two budget fractions.} Run Algorithm~\ref{alg:main}
with only the first budgets changed outside $H$:
\[
  \beta_v=\begin{cases}
  3\pi_v/8 & \text{if } v\in H,\\
  \rho\pi_v&\text{if } v\notin H,
  \end{cases}
 \qquad\text{where}\quad
 \rho=\frac{3+\eta}{8(1+\eta)} .
\]
Lemma~\ref{lem:first} holds for any budgets. As in the proof of
Theorem~\ref{thm:main}, adding~\eqref{eq:first} and~\eqref{eq:second}
bounds the cost by $\tfrac32L$ plus a coefficient times $\pi_v$ for
each vertex. To read off this coefficient outside $K$, move
$2\beta(\bar K)$ to the right in~\eqref{eq:first}. The resulting
term at $v\notin K$ is $2(1-y_v)\beta_v-2\beta_v=-2y_v\beta_v$.
For $v\in H$ the coefficient is at most $\tfrac32g_v$, as
in~\eqref{eq:slack}. For $v\notin H$ it is $4\rho g_v$ if $v$ lies in
the tree and $1-y_v/4-2\rho y_v$ otherwise. We chose $\rho$ such that
these agree at $g_v=\eta$. Indeed,
\[
 4\rho g_v-\Bigl(1-\frac{y_v}4-2\rho y_v\Bigr)=\frac{g_v-\eta}{2(1+\eta)}
 \ \ge\ 0\qquad\text{for } v\notin H .
\]
So the coefficient is at most $4\rho g_v$ whichever vertices the changed
growth retains. Since $4\rho=\tfrac32-\eta/(1+\eta)$, the first walk
costs at most
\begin{equation}\label{eq:candidateA}
             \tfrac32(L+P)-\frac{\eta}{1+\eta}P_{\mathrm{low}} .
\end{equation}
Step~3 can use either optimizer of Theorem~\ref{thm:pricing}.
Since $(x,y)$ is known here, we can also apply
Proposition~\ref{prop:round} directly to $z=x/2+u$, where the
supplement $u$ of Lemma~\ref{lem:first} is computed from the at most
$|V|$ intervals of $t$ on which $I_t$ is constant (Section~\ref{sec:threshold}). The interval
lengths are rational since the heights are rational, so $u$ and $z$
are rational as well.
All three choices give $\Phi(J)\le\Phi(z)$, which is all that the
proof of Lemma~\ref{lem:second} uses for this $z$.

\emph{Second walk: a tour through $H$.} This is threshold
rounding~\cite{bgsw} with the assumed TSP algorithm. The vector
$x/(1-\eta)$ crosses every cut that separates two vertices of $H$ at
least twice: apply~\eqref{eq:lp} to the shore that avoids $r$, which
contains a vertex $v\in H$ with $y_v\ge1-\eta$. Pass to the
shortest-path metric of $G$, adding the values of parallel edges, and
identify every class of vertices at distance zero from each other,
summing the values between classes and deleting loops. A cut of classes
lifts to a cut of the same value, and the scaled vector has length at
most $L/(1-\eta)$. Let $H'$ be the set of classes that meet $H$,
and $r'$ the class of $r$.

If $|H'|\ge2$, take $r'$ as the root, with requirement two for
the other classes of $H'$ and zero for all other classes. The scaled
vector is feasible for these requirements, so by the parsimonious
property some vector of length at most $L/(1-\eta)$ satisfies the cut
constraints and has degree two at the classes of $H'$ and degree
zero elsewhere. Restricted to $H'$, it is feasible for the subtour
relaxation on $H'$. If $|H'|\ge3$, the assumed algorithm
returns a tour through $H'$ of length at most
$(\tfrac32-\varepsilon)L/(1-\eta)$. If $|H'|=2$, the only feasible
solution of the subtour relaxation uses the edge between the two classes
twice, and so does our walk; its length is at most $L/(1-\eta)$, which
is at most $(\tfrac32-\varepsilon)L/(1-\eta)$ because
$\varepsilon\le1/2$. If $|H'|=1$, the walk stays at $r'$.
Expand the steps of the tour to shortest paths in $G$, and visit every
member of each visited class at no extra cost. In all cases, the length
of the walk is at most
\[
 \frac{3/2-\varepsilon}{1-\eta}L
 =\Bigl(\frac32-\frac{\eta}{2(1-\eta)}\Bigr)L
 \le\Bigl(\frac32-\frac{\eta}{2}\Bigr)L .
\]
The walk visits $H$. Since every $v\notin H$ has $g_v>\eta$, the
penalties for unvisited vertices total at most $P_{\mathrm{low}}/\eta$.
Thus the second walk costs at most
\begin{equation}\label{eq:candidateB}
           \Bigl(\frac32-\frac{\eta}{2}\Bigr)L+\frac{P_{\mathrm{low}}}{\eta} .
\end{equation}

\emph{The cheaper walk.} Give~\eqref{eq:candidateB} weight $\eta^2$
and~\eqref{eq:candidateA} weight $1-\eta^2$. Keeping the term
$\tfrac32(1-\eta^2)P$ intact, the additional coefficient of
$P_{\mathrm{low}}$ is $\eta-(1-\eta^2)\eta/(1+\eta)=\eta^2$.
The cheaper walk therefore costs at most
\begin{align*}
 &\Bigl(\frac32-\frac{\eta^3}{2}\Bigr)L
          +\frac32(1-\eta^2)P+\eta^2 P_{\mathrm{low}}
 \ \le\ \Bigl(\frac32-\frac{\eta^3}{2}\Bigr)L+
          \Bigl(\frac32-\frac{\eta^2}{2}\Bigr)P
 \ \le\ \Bigl(\frac32-\frac{\varepsilon^3}{16}\Bigr)(L+P),
\end{align*}
using $P_{\mathrm{low}}\le P$, $\eta^3\le\eta^2$ and $\eta^3/2=\varepsilon^3/16$.
Both walks are computed in polynomial time, and so is the
optimal solution of~\eqref{eq:lp}.
\end{proof}

\paragraph{Randomized transfer.}
Theorem~\ref{thm:strict} extends to randomized algorithms with both
guarantees in expectation. Only the second walk uses the TSP
algorithm. For walk costs $C_1,C_2$ we have
$\mathbb E[\min\{C_1,C_2\}]\le (1-\eta^2)C_1+\eta^2\mathbb E[C_2]$,
so the same calculation applies. For example, the expected LP-relative
bound of Gurvits, Klein and Leake~\cite[Lemma~13 and Corollary~14]{gkl}
allows $\varepsilon=10^{-34}$. They also note that the same guarantee
can be achieved without randomization. Song's preprint~\cite[Theorem~4.1]{song}
reports an expected LP-relative bound allowing $\varepsilon=10^{-18}$.
Corollary~\ref{cor:unconditional} uses only the derandomized algorithm of
Karlin, Klein and Oveis Gharan~\cite{kko}.

\begin{remark}[Comparing the relaxations]\label{rem:degrees}
Goemans and Williamson~\cite[Section~4.3.2]{gw} use variables
$z_U\ge0$ for $U\subseteq V\setminus\{r\}$, with penalty
$\sum_U z_U\sum_{v\in U}\pi_v$ and cuts $x(\delta(S))+2\sum_{U\supseteq S}z_U\ge2$
for nonempty $S\subseteq V\setminus\{r\}$. Their Section~4.3.1 notes
the analogous equivalence for prize-collecting Steiner tree.
Given $(x,y)$ in~\eqref{eq:lp},
choose $t$ uniformly in $(0,1]$ and let $z_U$ be the probability that
$\{v:y_v<t\}=U$. Then $\sum_{U\supseteq S}z_U=1-y_{\max}(S)$, so all
cuts hold and the penalty is unchanged. Conversely, keep $x$ and take
$y_v=[1-\sum_{U\ni v}z_U]_+$. For $v\in S$, every set containing $S$
contains $v$, so the cut constraints of~\eqref{eq:lp} hold and the
penalty does not increase. This equivalence needs no metric assumption.

In a metric we may also impose the degree constraints. Fix the heights
of a rational optimum of~\eqref{eq:lp} and take $a_v=2y_v$ for $v\ne r$.
The parsimonious property gives a vector of no greater length with
degree $2y_v$ at each $v\ne r$ and degree $\max_{v\ne r}a_v\le2$ at $r$, again with $\max\varnothing=0$.
The reverse inequality follows by inclusion.
\end{remark}

\Needspace{15\baselineskip}
\section{The formal proof}\label{sec:lean}

\newcommand{\pctspsource}[2]{\href{https://github.com/kchromatic/pctsp-three-halves-lean/blob/3d33e7425c9446109176639a786671ec2af7b207/#1}{\textcolor{navy}{#2}}}
\newcommand{\pctspfile}[2]{\pctspsource{#1}{\texttt{#2}}}
Our Lean~4~\cite{lean4} formalization of Algorithm~\ref{alg:main} and the reduction
of Theorem~\ref{thm:strict} is available on
\href{https://github.com/kchromatic/pctsp-three-halves-lean/releases/tag/v1.0.0}{\textcolor{navy}{GitHub (v1.0.0)}}
and \href{https://doi.org/10.5281/zenodo.25538425}{\textcolor{navy}{Zenodo}}~\cite{Lean}.
\pctspfile{Challenge.lean}{Challenge.lean} states the three results below for vertex penalties.
\pctspfile{Solution.lean}{Solution.lean} proves them in the namespace \texttt{PCTSP.Challenge}.

The hypothesis \pctspsource{Challenge.lean\#L195}{$\mathsf{TSP}(\varepsilon)$}
requires a deterministic polynomial-time algorithm that, given
a rational metric on at least three vertices and an optimal rational
subtour solution, returns a tour of length at most $3/2-\varepsilon$
times the LP optimum. Repeated visits can be shortcut.

\begin{center}\small
\renewcommand{\arraystretch}{1.12}
\begin{tabular}{@{}llll@{}}
\toprule
Result & Factor relative to~\eqref{eq:lp} & TSP hypothesis & Lean declaration\\
\midrule
Theorem~\ref{thm:main} & $3/2$ & None
  & \pctspfile{Solution.lean\#L288}{three\_halves}\\
Theorem~\ref{thm:strict} & $3/2-\varepsilon^3/16$ & $\mathsf{TSP}(\varepsilon)$
  & \pctspfile{Solution.lean\#L292}{transfer}\\
Specialization for Corollary~\ref{cor:unconditional} & $3/2-10^{-108}/16$ & $\mathsf{TSP}(10^{-36})$
  & \pctspfile{Solution.lean\#L298}{at\_kko}\\
\bottomrule
\end{tabular}
\end{center}

Given $G$, $c$, $\pi$ and $r$, each algorithm returns one closed walk
from $r$ of cost at most the stated factor times $L+P$ for every
feasible real solution $(x,y)$ of~\eqref{eq:lp}.

\paragraph{The $3/2$-approximation.}
Step~3 of Algorithm~\ref{alg:main} uses the
\pctspsource{PCTSP/ProjectedLoopV12.lean\#L47}{price updates} of
Appendix~\ref{sec:combjoin}, with one ordinary minimum-length $T$-join per price
vector. The appendix uses matching. The
\pctspsource{PCTSP/RuntimeOrdinaryV13.lean\#L24}{Lean implementation}
uses binary search, ellipsoid feasibility tests and rounding.
Algorithm~\ref{alg:main} never solves~\eqref{eq:lp}. Only the proof uses
the fractional join $x/2+u$ of Lemma~\ref{lem:first}.

Section~\ref{sec:price} deduces the equality of the minima in Theorem~\ref{thm:pricing}
from Proposition~\ref{prop:capacities}. In Lean we first prove this equality
by a variant of Proposition~\ref{prop:round}. We cap each coordinate of a
rational fractional $T$-join $z$ at one. Each step moves $z$ towards the
incidence vector of a $T$-join without increasing $\Phi$ and either finishes
the rounding or strictly enlarges $\{C\in\mathcal L:d_z(C)\le2\}$. Thus
\pctspsource{PCTSP/TwinRound.lean\#L133}{$|\mathcal L|+1$ steps}
suffice. \pctspsource{PCTSP/RealDiscountedV6.lean\#L129}{Fourier--Motzkin elimination}
extends the bound to real $z$. We then derive Proposition~\ref{prop:capacities}
by \pctspsource{PCTSP/CapacityPolyhedronV12.lean\#L97}{separation and extremality}.

\paragraph{The transfer.}
For rational $0<\varepsilon\le1/2$, we solve~\eqref{eq:lp} to find $H=\{v:y_v\ge 1-\varepsilon/2\}$
as in Section~\ref{sec:strict}. Before calling the TSP algorithm, the Lean implementation also
\pctspsource{PCTSP/RuntimeSubtourRoundV11.lean\#L33}{solves the subtour relaxation}.
A TSP algorithm as in Theorem~\ref{thm:strict} may ignore the supplied solution.

The specialization \texttt{at\_kko} assumes $\mathsf{TSP}(10^{-36})$.
Corollary~\ref{cor:unconditional} discharges this hypothesis using the theorem
of Karlin, Klein and Oveis Gharan~\cite{kko}, which is not formalized here.

Under $\mathsf{TSP}(\varepsilon)$, \pctspfile{PCTSP/PaperV13.lean\#L54}{PaperV13.lean}
also gives the factor $3/2-\varepsilon^3/24$ relative to the combined
relaxation in Theorem~\ref{thm:edge} and to the integral optimum in
Corollary~\ref{cor:routing}. For mixed penalties the factor
\pctspsource{PCTSP/RuntimeMixedCorrectV10.lean\#L168}{$3/2+\kappa$} holds
unconditionally for every fixed rational $\kappa>0$. For the prize-collecting
routing problems of Li~\cite{stroll}, Lean proves the reductions from
\pctspsource{PCTSP/RoutingPhiTimeV13.lean\#L135}{$\Phi$-TSP to multi-path TSP}
and from \pctspsource{PCTSP/RoutingMultiV13.lean\#L55}{multi-path TSP to PCTSP}
for a bounded number of prescribed vertices or pairs.

\paragraph{The machine statements.}
Each algorithm in the table runs in polynomial time and space in the bit model
on a deterministic multitape Turing machine. Indices are unary, numerators
and denominators binary. The walk records edges as well as vertices to
distinguish parallel edges. For the $3/2$-approximation with
Frank--Tardos weight reduction (Appendix~\ref{sec:strongpoly}), a
\pctspsource{PCTSP/RuntimeProjectedMainV13.lean\#L58}{separate theorem}
bounds the operation count in the formal cost model by a polynomial in $|V|+|E|$.

We use Mathlib~\cite{mathlib}, CSLib's machine model~\cite{cslib}
and routines with their time bounds from the
\href{https://github.com/Alimi-Moemke-Research/wtap-lean/tree/6df0fc79ac653f3561065491e1ebe4af4421e2c4/Uniform/Frontier}{\textcolor{navy}{weighted tree augmentation formalization}}
by Alimi, Byrka and M\"omke.

\paragraph{Verification.}
With Lean~4.37.0 and the pinned dependencies, \pctspfile{verify.sh}{./verify.sh} builds the proofs, audits their
axioms and replays them in the Lean kernel.
In a fresh checkout, \mbox{\pctspfile{comparator.json}{lake comparator -{}-config comparator.json}}
checks the proofs against the three statements marked by placeholders
in \texttt{Challenge.lean} and allows only \texttt{propext}, \texttt{Classical.choice} and \texttt{Quot.sound}.
The three results are registered as \mbox{PALOMAR-2026-12-22-000135}, version~1.

\Needspace{9\baselineskip}
\section*{Declaration of AI use}
Over several months, I made extensive use of large language models, primarily OpenAI's ChatGPT, in the research leading to this paper.
Their contributions included the development of algorithmic ideas, the discovery and
simplification of proofs, and the preparation of the manuscript.
I also used Anthropic's Claude to critically examine the arguments,
explore alternative proofs, and improve the exposition.
ChatGPT also generated the Lean~4 formalization~\cite{Lean}.
I take full responsibility for the contents of this paper.

\appendix

\section{Further properties of discounted joins}\label{sec:extras}

We use the notation of Section~\ref{sec:price}.

\subsection{Prices for the regions}\label{sec:minmax}

For a $T$-join $J$, let $k_J(C)=d_J(C)/2$ be the number of passages of
$J$ through the region $C$. The toll $\lambda_C$ per crossing beyond
the first two is fixed. We will vary a price $s_C$ per passage
between zero and $2\lambda_C$.

\begin{corollary}\label{cor:minmax}
If every region of $\mathcal L$ has a free interior, then
\begin{equation}\label{eq:minmax}
 \min_{J}\Phi(J)
  =\max_{0\le s\le 2\lambda}\ \min_J
    \Bigl(\ell(J)+\sum_{C\in\mathcal L}s_C\bigl(k_J(C)-1\bigr)\Bigr),
\end{equation}
where both minima range over $T$-joins and the maximum over price
vectors $s\in\mathbb R^{\mathcal L}$ with $0\le s_C\le2\lambda_C$.
\end{corollary}
\begin{proof}
Let $Z$ be the polytope of fractional $T$-joins with entries at most
one, and let $f(w,s)=\ell(w)+\sum_Cs_C(d_w(C)/2-1)$. For every $w$, the
maximum of $f(w,s)$ over $0\le s\le2\lambda$ is $\Phi(w)$, attained at
$s_C=2\lambda_C$ if $d_w(C)>2$ and at $s_C=0$ otherwise. By
Theorem~\ref{thm:pricing} and von Neumann's minimax theorem~\cite{vnm}
applied to the vertices of the two polytopes,
\[
 \min_J\Phi(J)=\min_{w\in Z}\max_s f(w,s)=\max_s\min_{w\in Z}f(w,s).
\]
For fixed $s$, the function $f(\cdot,s)$ is the length under the
nonnegative weights $\ell_e+\sum_{C:\,e\in\delta(C)}s_C/2$, minus the
constant $\sum_Cs_C$. By the theorem of Edmonds and Johnson~\cite{ej}, its
minimum over $Z$ is attained by a $T$-join.
\end{proof}

For disjoint regions, contracting each region turns its toll into a
penalty on the degree of a single vertex. A related term occurs in the
star reconnection relaxation of Gupta, Sohrabi and Tun\c{c}el for
graphic TSP~\cite[Appendix~C.3]{gst}. In their notation
let $a=y(S_H)=\sum_{e\in S_H}y_e$ be the total value of the spokes of
a star, $b=y_{c_S}$ the value of its connector, and $k=k_S$ its number
of spokes. The degree of the auxiliary vertex without its loop is $a+b$.
Their objective contains the term
\[
  \max\{b,k-1-a\}=k-1-a+[a+b-(k-1)]_+ ,
\]
a toll on the degree beyond $k-1$. In Theorem~\ref{thm:pricing} the
regions may be nested, and a tree of length zero in each block enforces
the bound for all regions inside it at once.

\subsection{How much the free interiors matter}\label{sec:freeint}

Write $\mu_\ell$ and $\mu^{\mathrm{lin}}_\ell$ for the left and the right
side of~\eqref{eq:minmax} with lengths $\ell$. If an edge set $U$
connects each region of $\mathcal L$ internally, then, without any
assumption on free interiors,
\[
                      0\le \mu_\ell-\mu^{\mathrm{lin}}_\ell\le\ell(U).
\]
The lower bound holds termwise, since
$s_C(k_J(C)-1)\le2\lambda_C[k_J(C)-1]_+=\lambda_C[d_J(C)-2]_+$ for
$0\le s_C\le2\lambda_C$. For the upper bound, let $\ell'$ agree with
$\ell$ except that $\ell'_e=0$ for $e\in U$. Then every region has a free
interior under $\ell'$, and since $T$-join forests are edge sets,
\[
\mu_\ell\le\mu_{\ell'}+\ell(U)=\mu^{\mathrm{lin}}_{\ell'}+\ell(U)
\le\mu^{\mathrm{lin}}_\ell+\ell(U),
\]
by Corollary~\ref{cor:minmax} for $\ell'$ and because $\ell'\le\ell$.

The bound is attained. Take four terminals $a,b,c,d$ and one region
$C=\{w_1,w_2\}$ with toll $\lambda_C=1$, edges $aw_1$, $bw_1$, $cw_2$,
$dw_2$ of length zero, edges $ac$ and $bd$ of length one, and the edge
$w_1w_2$ of length $\tau\in[0,1]$. These are all the edges. We may
cancel pairs of copies of an edge, since this preserves parity and
cannot increase either cost. Among edge sets, the choice of a subset
of $\{ac,bd\}$ determines the $T$-join by parity. Choosing
none, one or both of these edges gives discounted costs $2$, $1+\tau$
and $2$, and linear costs $s_C$, $1+\tau$ and $2-s_C$, respectively.
Thus $\mu_\ell=1+\tau$ and $\mu^{\mathrm{lin}}_\ell=1$, attained at $s_C=1$,
while $\ell(U)=\tau$ for $U=\{w_1w_2\}$. For $\tau>0$ the region has no
free interior, and the minimum of $\Phi$ over $T$-joins exceeds its
minimum over fractional $T$-joins, which equals
$\mu^{\mathrm{lin}}_\ell=1$: the proof of Corollary~\ref{cor:minmax}
shows that $\min_{w\in Z}\Phi(w)=\mu^{\mathrm{lin}}_\ell$ without using
free interiors. For $\tau=0$ the
example shows why an optimal join cannot be read off from optimal prices
alone: all four $T$-join edge sets have linear cost $1$ at the optimal price
$s_C=1$, but only the two joins with one passage through $C$ minimize
$\Phi$.

\begin{figure}[tb]
\centering
\begin{tikzpicture}[x=1cm,y=.88cm,line cap=round,every node/.style={font=\small}]
\foreach \x/\t/\name in {0/0/{Fractional optimum},5.05/1/{Forest using $ac$},10.1/2/{Forest using $bd$}}{
\begin{scope}[xshift=\x cm]
\path[fill=sea!7,draw=sea,densely dashed,rounded corners=8pt] (-1.29,-.45) rectangle (1.29,.45);
\foreach \u/\xx/\yy in {a/-1.68/1.2,b/-1.68/-1.2,c/1.68/1.2,d/1.68/-1.2,u/-.59/0,v/.59/0}
  \coordinate (\u) at (\xx,\yy);
\draw[gray!65] (a)--(c)--(v)--(d)--(b)--(u)--(a) (u)--(v);
\ifnum\t=0
\draw[navy,very thick,densely dotted] (a)--(c)--(v)--(d)--(b)--(u)--cycle;
\node[above] at (0,1.2) {$1/2$};
\node[above] at (0,0) {$0$};
\else
\draw[sea,ultra thick] (u)--(v);
\ifnum\t=1
\draw[treeedge] (a)--(c) (b)--(u) (v)--(d);
\else
\draw[treeedge] (b)--(d) (a)--(u) (v)--(c);
\fi
\fi
\foreach \n/\side in {a/left,b/left,c/right,d/right}
{\node[dot] at (\n){}; \node[\side,inner sep=3pt] at (\n){$\n$};}
\node[dot] at (u){}; \node[left,inner sep=3pt] at (u){$w_1$};
\node[dot] at (v){}; \node[right,inner sep=3pt] at (v){$w_2$};
\node at (0,-1.73) {\name};
\end{scope}}
\end{tikzpicture}
\caption{At $\tau=0$ the dotted edges have value $1/2$ and the free
edge $w_1w_2$ has value zero. Ignoring that edge gives the midpoint
of the two optimal forests on the right.}
\label{fig:capacity}
\end{figure}
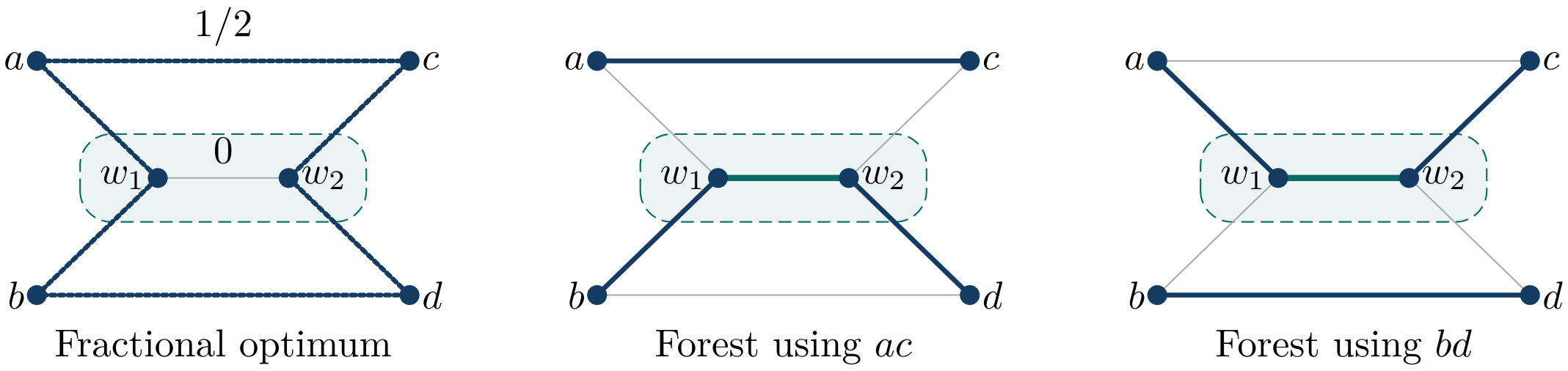

The same instance with $\tau=0$ illustrates the role of $D$ in
Section~\ref{sec:capacities}. The point on the left of
Figure~\ref{fig:capacity}, with $\sigma_C=0$, is feasible
for~\eqref{eq:joinlp} with the original weights. Its edge vector
averages the join using all four spokes and the join $\{ac,bd\}$.
It is a vertex. The tight singleton cuts of the terminals determine
the spoke values from $z_{ac},z_{bd}$. The tight cut of $\{a,w_1\}$
and $z_{w_1w_2}=0$ force $z_{ac}=z_{bd}$, and $d_z(C)=2$ gives
$z_{ac}+z_{bd}=1$. In~\eqref{eq:capacity} with $D=\{w_1w_2\}$,
the corresponding point lies halfway between two distinct forest
vectors. Both forests need the free edge.

\subsection{Strong polynomiality}\label{sec:strongpoly}

Algorithm~\ref{alg:main} can be implemented in strongly polynomial time.
The growth and the pruning use a strongly polynomial number of
arithmetic operations on numbers of polynomial bit length
(Section~\ref{sec:growth}). It suffices to preserve
comparisons between $T$-join forests, since deleting cycles, including
pairs of copies of an edge, cannot increase $\Phi$. For such a forest
$J$, write $\Phi(J)$ as the scalar
product of the weight vector $(\ell,\lambda)$ with the integral vector
$(\chi^J,([d_J(C)-2]_+)_{C\in\mathcal L})$, whose entries lie between
zero and $|E|$. The weight reduction of Frank and Tardos~\cite{ft},
applied to $(\ell,\lambda)$ with $N=(|E|+|\mathcal L|)(|E|+1)+1$,
computes in strongly polynomial time integral weights of bit length
polynomial in $|E|+|\mathcal L|$ whose scalar product with every
integral vector of $\ell_1$-norm less than $N$ has the same sign as the
scalar product of $(\ell,\lambda)$ with that vector. These test vectors include the unit vectors, so nonnegativity and
the edges of length zero are preserved, and they include all differences
of the coefficient vectors above. Either Section~\ref{sec:priceproof}
or Appendix~\ref{sec:combjoin} now runs in time polynomial in the
graph and family sizes alone. The returned forest minimizes $\Phi$
for the new weights and hence for the original weights. This argument
only needs comparisons between integral forests.

\subsection{Rounding a supplied fractional join}\label{sec:given}

\begin{proposition}\label{prop:round}
Under the hypotheses of Theorem~\ref{thm:pricing}, given a rational
fractional $T$-join $z$, one can find a $T$-join forest $J$ with
$\Phi(J)\le\Phi(z)$ using at most $|\mathcal L|+1$ ordinary
minimum-length $T'$-join computations in auxiliary graphs and
polynomial additional work.
\end{proposition}
\begin{proof}
Clip $z$ at one. Write $\gamma_C(w)=d_w(C)/2-1$ and give each region a
counter $t_C=[\gamma_C(z)]_+$. Initially all regions are active. Whenever
a counter is zero, remove its region and all its descendants from
the active family $\mathcal H$. Repeat the following steps.
\begin{enumerate}
\item Contract the maximal removed regions as blocks. Use the construction
of Proposition~\ref{prop:capacities} with a minimum-cost perfect
$b$-matching. Give each surviving edge $e$ cost
$\ell_e+\sum_{C\in\mathcal H:\,e\in\delta(C)}\lambda_C$
and give the loops cost zero. Prescribe $b_X=2$ at each block $X$.
At every other vertex $v$, take the unique
$b_v\in\{\deg_G(v),\deg_G(v)+1\}$ that is odd precisely when $v\in T$.
Here $\deg_G(v)$ counts incident edges in the original graph, including
parallel edges. Lift the matching and delete cycles to obtain $J$.
\item If $\gamma_C(J)\ge0$ for every active $C$, return $J$.
Otherwise take $\delta=\min\{t_C:C\in\mathcal H,\ d_J(C)=0\}$.
Set $t_C\gets t_C+\delta \gamma_C(J)$ for all active $C$, then remove
zero counters and their descendants.
\end{enumerate}
The only negative rate $\gamma_C(J)$ is $-1$. Thus the counters stay
nonnegative, and each update removes at least one active region.

For the proof only, put $\tilde z=z+\sum\delta\chi^J$ and $q=1+\sum\delta$
over the updates so far. The vector $\tilde z/q$ is a convex combination
of the clipped $z$ and forest incidence vectors, hence is a fractional
join with entries at most one. For each active $C$ we have
$t_C=d_{\tilde z}(C)/2-q$, and each current block
$X$ satisfies $d_{\tilde z}(X)\le2q$. Indeed, a new maximal block comes from a
zero counter, and a block that remains maximal gains at most $2\delta$
crossings. No bound is needed on $\tilde z$ for a proper descendant of a block.

Write $F_{\mathcal H}(w)=\ell(w)+\sum_{C\in\mathcal H}
\lambda_C(d_w(C)-2)$. Initially $F_{\mathcal H}(z)\le\Phi(z)$.
At each vertex $v$ outside the blocks, the degree in $\tilde z/q$
is at most $\deg_G(v)\le b_v$.
At a block $X$ the bound $d_{\tilde z}(X)\le2q$ gives degree at most two.
The loop construction gives a feasible fractional perfect
$b$-matching, so the minimum matching exists and
gives $F_{\mathcal H}(J)\le F_{\mathcal H}(\tilde z/q)$. Here the paths added
inside blocks are free even for the new costs, since no active region
lies inside a block. Averaging in $\delta$ copies of $J$ therefore
cannot increase $F_{\mathcal H}(\tilde z/q)$. With the updated counters
and $q$, each region $C$ about to leave $\mathcal H$ contributes
$2\lambda_C t_C/q\ge0$, even if it leaves because an ancestor's
counter reached zero. Removing these terms cannot increase the value.
At return every removed region is crossed at most twice and every
active region at least twice. Hence $\Phi(J)=F_{\mathcal H}(J)\le\Phi(z)$.

The counters retain a common denominator and their maximum grows by
a factor of at most $|E|+1$ per update. For the matching, we use
the vertex-splitting construction in~\cite[Section~31.1]{schrijver},
a variant of Tutte's reduction from factors to perfect
matchings~\cite{tutte}. Split each vertex $v$ into $b_v$ copies and use
every compatible pair of copies, including distinct copies at $v$ for a loop.
For each pair of copies we can retain a single cheapest edge at the
current costs, recording which original edge it represents. The resulting
perfect matching problem has polynomial size.
Equivalently, take all copies as terminals and add the same surcharge
to every edge, larger than the sum of all the original costs in this
auxiliary graph. Since a perfect matching exists, a minimum join then
has exactly half as many edges as vertices and is a cheapest perfect
matching. This proves the claimed bound.
\end{proof}

\section{A combinatorial algorithm for discounted joins}\label{sec:combjoin}

Here we solve the optimization problem of Theorem~\ref{thm:pricing}
without any fractional input. Each iteration computes one ordinary
minimum-length $T$-join in the original graph. The key is to bound
the number of iterations needed to halve the error independently of
the magnitudes of the tolls.

\subsection{The algorithm}

Throughout this appendix, $\ell$ and $\lambda$ denote the integral
weights after the tie-breaking in~\eqref{eq:encodejoin}. It suffices
to compute $\OPT=\min_J\Phi(J)$ for these weights. Write
$k=|\mathcal L|$ and $m=|E|$. If $k=0$, solve an ordinary join
problem. Henceforth assume $k\ge1$.
For prices $0\le p\le\lambda$ per crossing, put
\[
 g_C(w)=d_w(C)-2,\qquad
 f(w,p)=\ell(w)+p\cdot g(w),\qquad \psi(p)=\min_J f(J,p).
\]
Each passage accounts for two crossings, so the price per passage
in~\eqref{eq:minmax} is $s_C=2p_C$. The toll $\lambda_C$ stays fixed
as $p_C$ varies. Since $\Phi(w)=\max_{0\le p\le\lambda} f(w,p)$,
each $\psi(p)$ is a lower bound on $\OPT$. To evaluate it, add $p_C$
to the length of every edge crossing $C$ for each $C\in\mathcal L$,
find an ordinary minimum-length $T$-join and subtract $2\sum_C p_C$
from its length. Use Edmonds's reduction~\cite{edpost} to shortest
paths and minimum-weight perfect matching~\cite{matching}, as
described in~\cite[Section~3]{ej}.
Delete cycles to obtain a minimizing forest. Break ties in a fixed order.

At the start of each phase we maintain a price vector $p$ and an
error bound $\Delta$ satisfying
\[
  \psi(p)\le\OPT\le\psi(p)+\Delta .
\]
Start at $p=0$ and let $\Delta=\Delta_0$ be the least power of two
at least $\max\{1,m\sum_C\lambda_C\}$. Indeed, a minimum-length
$T$-join forest at price zero has length $\psi(0)$ and crosses each
region at most $m$ times. Put $M=k(m+2)^2$, so
$\|g(J)\|_2^2\le M$ for every forest, and set $N=k^3 M$.

\paragraph{One phase.}
Start with $q_1=p$ and set $\eta=\Delta/(2M)$. For $i=1,\ldots,N$,
compute a forest $J_i$ attaining $\psi(q_i)$ and set
\begin{equation}\label{eq:priceupdate}
 q_{i+1,C}=\min\{\lambda_C,\max\{0,q_{i,C}+\eta g_C(J_i)\}\}
 \qquad(C\in\mathcal L).
\end{equation}
This is a projected subgradient step for $-\psi$. The subgradient
method goes back to Shor~\cite{shor}, with classical analyses
in~\cite{polyak,hwc}. Here $f(J_i,\cdot)$ is affine, bounds $\psi$ from above
and agrees with it at $q_i$, so $-g(J_i)$ is a subgradient of $-\psi$
there. Subject to the bounds, a region crossed more than twice becomes
more expensive, a missed region becomes cheaper, and a single passage
leaves the price unchanged. Keep a tested $q_i$ with largest $\psi(q_i)$
as the new $p$ and halve $\Delta$.

Repeat until $\Delta<1$. Then $\OPT=\lceil\psi(p)\rceil$ by integrality.
Recover the forest as in Section~\ref{sec:priceproof}. In particular
we need no rule for selecting a discounted optimum among the joins
tied at a given price (see Appendix~\ref{sec:freeint}).

\paragraph{Running time.}
Each phase uses $N=k^4(m+2)^2$ ordinary minimum-length join
computations. There are $1+\log_2\Delta_0$ phases. In every executed
phase $\Delta$ is an integer, so all prices remain multiples of
$1/(2M)$ in $[0,\lambda]$. Multiplication by $2M$ thus gives integer
lengths for each join computation. The algorithm is weakly polynomial,
with the phase count depending on the bit length of the weights,
including the extra bits in~\eqref{eq:encodejoin}. For the strongly
polynomial implementation, apply the weight reduction of Frank and
Tardos as in Appendix~\ref{sec:strongpoly} before encoding the tie-break.
It remains to show that each phase halves the error bound.

\subsection{Why a phase halves the error}

Fix the starting $p$ and $\Delta$ of the phase. The key is that
some optimal price vector $q^*$ lies close to $p$. We will find a
box containing such a vector, then bound the progress of the updates
by tracking their squared distance to $q^*$. The algorithm itself
always uses the full intervals in~\eqref{eq:priceupdate}.

\paragraph{Constructing the box.}
We would like each price to vary by up to $\varrho=k\Delta/2$.
If $p_C>\varrho$, even the lowest such price for $C$ is positive.
Absorbing this lower bound into the lengths makes every edge of
$\delta(C)$ more expensive, which can destroy the free interior of a
strict ancestor of $C$. We therefore fix the prices of these ancestors.
Only the regions whose prices still vary will need free interiors.

Call a region $X$ \emph{fixed} if it strictly
contains a region $C$ with $p_C>\varrho$. Define a box $[p^-,p^+]$ by
\[
 [p_C^-,p_C^+]=
 \begin{cases}
  \{\min\{\lambda_C,p_C+\Delta/2\}\} & \text{if $C$ is fixed},\\
  [0,\lambda_C]\cap[p_C-\varrho,p_C+\varrho] & \text{otherwise}.
 \end{cases}
\]
Every price in the box differs from $p$ by at most $\varrho$ in each
coordinate. We claim that
\begin{equation}\label{eq:nearbox}
              \max_{p^-\le q\le p^+}\psi(q)=\OPT .
\end{equation}
For a join $J$ write
\[
 \Psi(J)=\max_{p^-\le q\le p^+}f(J,q)
         = f(J,p^-)+\sum_C(p_C^+-p_C^-)[g_C(J)]_+ .
\]
This is a discounted join objective up to a constant. Absorb $p^-$
into the edge lengths, keeping the constant $-2\sum_C p_C^-$.
Use tolls $p_C^+-p_C^-$ on just the regions whose prices vary.
These regions still have free interiors. Indeed, if $p_C^->0$, then
$C$ is fixed or $p_C>\varrho$. In either case all its strict ancestors
are fixed. By laminarity, any region containing both ends of an edge
of $\delta(C)$ must be a strict ancestor of $C$. Thus no edge internal
to a region $X$ with $p_X^+>p_X^-$ increases in length.
Corollary~\ref{cor:minmax} now applies to the modified lengths and
tolls. Taking the passage prices there to be $s_C=2(q_C-p_C^-)$ gives
\[
  \max_{p^-\le q\le p^+}\psi(q)=\min_J\Psi(J).
\]
Deleting cycles cannot increase $\Psi$, and $\psi(q)\le\OPT$ for all
$q$. It remains to show $\Psi(J)\ge\OPT$ for every $T$-join forest $J$.
A gain of $\Delta$ over $f(J,p)$ suffices, since the phase invariant
gives
\[
 f(J,p)+\Delta\ge\psi(p)+\Delta\ge\OPT .
\]

\emph{Suppose $J$ misses a fixed region $X$, so $d_J(X)=0$.}
It misses every descendant of $X$, since an edge in $J[X]$ would
give a nonterminal leaf. Choose an inclusion-minimal region
$C\subsetneq X$ with $p_C>\varrho$. It is unfixed. Decreasing its price
by $\varrho$ gains $2\varrho=k\Delta$ because $g_C(J)=-2$. For each fixed region
the price rises by at most $\Delta/2$, so the loss is at most $\Delta$
since each coordinate of $g(J)$ is at least $-2$. There are at most
$k-1$ fixed regions, and the other unfixed prices can stay at $p$.
Thus $\Psi(J)\ge f(J,p)+\Delta\ge\OPT$.

\emph{Otherwise $J$ crosses every fixed region at least twice.}
Raising the fixed prices then causes no loss. If $\Psi(J)=\Phi(J)$
we are done. Otherwise some coordinate fails to attain its unrestricted
maximum. Either $g_C(J)>0$ and $p_C^+<\lambda_C$, in which case
$p_C^+-p_C\ge\Delta/2$, or $g_C(J)<0$ and $p_C^->0$, in which case
$C$ is unfixed and $p_C-p_C^-=\varrho$. The nonzero excess $g_C(J)$ is
even, since $C$ avoids $T$. Thus this coordinate alone gains at least
$\Delta$, and the others can contribute nonnegative gains. Again
$\Psi(J)\ge f(J,p)+\Delta\ge\OPT$. This proves~\eqref{eq:nearbox}.

\paragraph{Summing the updates.}
Choose a maximizer $q^*$ in~\eqref{eq:nearbox}. Then
$f(J_i,q^*)\ge\psi(q^*)=\OPT$ for every $i$. Since clipping to
$[0,\lambda]$ cannot increase the distance to $q^*$,
expanding the square in~\eqref{eq:priceupdate} gives
\[
 2\eta\bigl(\OPT-\psi(q_i)\bigr)
 \le 2\eta\,g(J_i)\cdot(q^*-q_i)
 \le \|q_i-q^*\|_2^2-\|q_{i+1}-q^*\|_2^2+\eta^2 M .
\]
Sum over $i$, use $\|p-q^*\|_2^2\le k\varrho^2$ and divide by $2\eta N$.
We obtain
\[
 \OPT-\max_i\psi(q_i)
 \le \frac{k\varrho^2}{2\eta N}+\frac{\eta M}{2}
 =\frac{\Delta}{4}+\frac{\Delta}{4}=\frac{\Delta}{2}.
\]
Thus the best tested price and the halved bound satisfy the invariant
for the next phase. The box and $q^*$ occur only in the proof.

\section{Edge penalties and prescribed endpoints}\label{sec:apps}

\subsection{Penalties for untraversed edges}\label{sec:edges}

Suppose that a closed walk from $r$ in $G$ also pays a penalty
$p_e\ge0$ for every edge $e$ that it does not traverse; visiting both
ends of $e$ does not suffice. With edge penalties alone, this is the
minimization version of the prize-collecting rural postman problem.
The profit formulations of Ar\'aoz, Fern\'andez and
Zoltan~\cite{afz} and Ar\'aoz, Fern\'andez and Meza~\cite{afm}
maximize the prizes collected minus length. Subtracting this profit
from the sum of all prizes gives our cost, so optimal walks agree
but approximation ratios need not transfer. For minimization, Li, Li,
Li, Xie and Yang~\cite[Theorem~4.5]{rural} give a ratio below $1.6$.
We add to~\eqref{eq:lp} a variable $y_e$, the height of the edge $e=uv$, with
\begin{equation}\label{eq:edge}
       0\le y_e\le\min\{x_e,y_u,y_v\},
       \qquad\text{and add }\ \sum_{e\in E}(1-y_e)p_e
       \ \text{ to the objective.}
\end{equation}
A walk gives a feasible solution of the same cost, with $y_e$
indicating whether $e$ is traversed. The new constraints are explicit,
so this relaxation can be solved as~\eqref{eq:lp}.

Why not place the whole penalty of an edge at its midpoint? A walk can
visit the midpoint and turn back. Li et al.~\cite[Section~1.3]{rural}
show that a decoding that traverses every edge whose midpoint was
visited can lose a factor approaching two, even for an optimal walk in
the subdivided instance. For required edges, Li et al.~\cite[Section~6
and Corollary~A.2]{rpp} replace each edge by a long chain, following
Lampis~\cite[Section~2.1]{lampis}. We use such chains and spread the
penalty of an optional edge evenly over the internal vertices of its
chain. A short excursion then collects only a small part of the penalty.
When decoding it we may choose between paying the penalty and traversing
the original edge out and back.

\begin{theorem}\label{thm:edge}
For every fixed integer $m\ge2$, an $\alpha$-approximation for vertex
penalties relative to~\eqref{eq:lp} yields an
$\alpha m/(m-1)$-approximation for vertex and edge penalties relative
to~\eqref{eq:lp} with~\eqref{eq:edge}. The reduction preserves
polynomial running time and determinism. In particular, under the
hypothesis of Theorem~\ref{thm:strict}, the choice
$m=1+\lceil72/\varepsilon^3\rceil$ gives the ratio
$3/2-\varepsilon^3/24$.
\end{theorem}

\begin{proof}
Replace each edge $e=uv$ by its own chain of $m$ links, each of length
$c_e/m$, and give each of the $m-1$ internal vertices of the chain the
penalty $p_e/(m-1)$. Keep the original vertex penalties. A feasible
solution of the edge relaxation lifts to a solution of the vertex
relaxation on the subdivision with the same cost. Put $x_e$ on every
link of the chain of $e$ and give each internal vertex height $y_e$.

For a shore $S'$ of the subdivision avoiding $r$, let $S=S'\cap V$.
Each edge of $\delta_G(S)$ has at least one link crossing the new cut,
so its capacity is at least $x(\delta_G(S))$. This covers all original
vertices in $S'$. For an internal vertex in $S'$ on the chain of $e$,
either an end of $e$ lies in $S$ and has height at least $y_e$, or at
least two links cross, contributing $2x_e$ or more. In both cases the
cut has capacity at least $2y_e$. Hence the optimum on the subdivision
is at most the optimum of the edge relaxation.

Run the vertex algorithm on the subdivision. If it requires a metric,
take the shortest-path completion and add the values of parallel
edges; as in Section~\ref{sec:strict}, identify vertices at distance
zero, summing the penalties within each class, taking the largest height
in each class and summing the values between classes, and give the
class of $r$ penalty zero. Cuts of classes lift to cuts of the same
value, and neither the length nor the penalties of the fractional
solution increase. Expand metric steps to paths, and visit every member
of each visited class at no extra cost.

Split the walk at its visits to original vertices. Each piece runs
inside one chain. Replace every piece joining opposite ends of a
chain by one traversal of the original edge, and delete every piece
returning to its starting end. This preserves visits to original
vertices. Each piece joining opposite ends costs at least $c_e$, so
the total cost on a chain with such a piece cannot increase.
Consider a chain without such a piece. If no internal vertex was
visited, the walk paid $p_e$ on the chain, and we pay $p_e$ for the
untraversed edge. Otherwise let $k\ge1$ be the number of internal
vertices visited. The excursions into the chain from either end reach an
initial segment of the chain and return; their largest depths in links,
one for each end, sum to at least $k$. So the chain contributed at
least
\begin{equation}\label{eq:decode}
 \frac{2kc_e}{m}+\Bigl(1-\frac{k}{m-1}\Bigr)p_e
 \ \ge\ \Bigl(1-\frac1m\Bigr)\min\{2c_e,p_e\},
\end{equation}
since the left side is affine in $k\in[0,m-1]$, with value $p_e$ at
$k=0$ and $2c_e(1-1/m)$ at $k=m-1$. An end of the chain was visited, so
we can either pay $p_e$ or traverse $e$ there out and back, at cost
$\min\{2c_e,p_e\}$. Doing so for all chains costs at most $m/(m-1)$
times the previous total, and the additional visits only reduce
penalties. The subdivision adds $(m-1)|E|$ vertices.

With $m=1+\lceil72/\varepsilon^3\rceil$, Theorem~\ref{thm:strict}
gives the ratio
\[
  \frac{m}{m-1}\Bigl(\frac32-\frac{\varepsilon^3}{16}\Bigr)
   \le \frac32-\frac{\varepsilon^3}{16}+\frac{3}{2(m-1)}
   \le \frac32-\frac{\varepsilon^3}{16}+\frac{\varepsilon^3}{48}
   = \frac32-\frac{\varepsilon^3}{24}.
\]
The number of links per edge is a constant for fixed $\varepsilon$,
albeit a large one for the known value of $\varepsilon$.
\end{proof}

Theorem~\ref{thm:main} alone thus gives the ratio $3/2+\kappa$ for
every fixed $\kappa>0$, and Corollary~\ref{cor:unconditional} gives a
ratio strictly below $3/2$, also for the problem with edge penalties
alone studied in~\cite{rural}.

\paragraph{Integrality gaps.}
For required edges, the corresponding comparison is in Li et
al.~\cite[Theorem~A.3]{rpp}. Let $\gamma_V$, $\gamma_E$ and
$\gamma_{VE}$ be the integrality gaps of the relaxations above for
vertex penalties, edge penalties and both. Then
\[
                       \gamma_{VE}=\gamma_E=\gamma_V .
\]
Indeed, for a fixed instance with both kinds of penalties, decode an
optimal walk of each subdivision. By the proof of Theorem~\ref{thm:edge},
the optimal cost in the original instance is at most $\gamma_V m/(m-1)$
times the optimum of the combined relaxation for every $m\ge2$.
Letting $m$ tend to infinity gives $\gamma_{VE}\le\gamma_V$.
Clearly $\gamma_E\le\gamma_{VE}$. For
$\gamma_V\le\gamma_E$, use the leaf construction of Li et
al.~\cite[Section~1.3]{rural}: replace the penalty $\pi_v$ of each
vertex $v\ne r$ by the same penalty on a new edge $vv'$ of length zero
to a new leaf $v'$. A walk can traverse this edge at no cost when it
reaches $v$, and it must reach $v$ to traverse it, so the optimum is
unchanged. A solution of the vertex relaxation extends to the edge
relaxation with the same cost by setting $y_{v'}=y_{vv'}=y_v$,
$x_{vv'}=2y_v$ and $y_e=0$ on the original edges: the original cuts
cover the original vertices, and a shore containing $v'$ either contains
$v$ or receives $2y_v$ from the new edge. So the optimum of the
relaxation does not increase.

\subsection{A fixed number of prescribed vertices or pairs}\label{sec:related-prob}

We return to vertex penalties in a metric. In prize-collecting
$\Phi$-TSP in the notation of Li~\cite{stroll} (the letter $\Phi$ is
Li's and unrelated to our objective~\eqref{eq:phi}), the input
specifies a set $I$ of prescribed vertices, an even subset $T$ of $I$
and a partition of $I$. A solution is an edge multiset $F$ with
$\Odd(F)=T$. The visited vertices are $I\cup V(F)$, including isolated
prescribed vertices. Every component of $(I\cup V(F),F)$ must meet
$I$, and each part of the partition must lie in one component. The
cost is the length of $F$ plus the penalties of unvisited vertices.
In prize-collecting multi-path TSP one instead buys one walk for each
prescribed pair of endpoints and pays the penalty of each vertex that no
walk visits.

\begin{corollary}\label{cor:routing}
Under the hypothesis of Theorem~\ref{thm:strict}, for every fixed
integer $k_0\ge1$ there is a polynomial-time
$(3/2-\varepsilon^3/24)$-approximation, relative to the optimum, for
prize-collecting $\Phi$-TSP with $1\le|I|\le k_0$ and for
prize-collecting multi-path TSP with at most $k_0$ prescribed pairs.
\end{corollary}
\begin{proof}
By Li~\cite[Theorem~1.1 and Corollary~1.2]{stroll}, for every fixed
$k_0$ and every fixed $\kappa>0$, a polynomial-time
$\alpha$-approximation for PCTSP yields a polynomial-time
$(\alpha+\kappa)$-approximation for each of these two problems; the
statement for prescribed pairs uses Li's Appendix~A, because parity and
connectivity alone do not determine a pairing. Li states the transfer
for polynomial time. It preserves determinism once ties are broken in
a fixed order. Besides the PCTSP algorithm, Li's Algorithm~1 uses
shortest paths, Goemans--Williamson growth~\cite{gw}, and minimum joins
with laminar duals~\cite[Lemmas~2.1 and~2.2]{stroll}. For the latter,
Traub, Vygen and Zenklusen~\cite[Lemma~18 in the preprint]{tvz} use
Karzanov's uncrossing algorithm~\cite{karzanov}. The remaining choices
in Li's Algorithms~2 and~3 and Appendix~A are made by enumeration,
dynamic programming and recursive calls. Take
$\alpha=3/2-\varepsilon^3/16$ from Theorem~\ref{thm:strict} and
$\kappa=\varepsilon^3/48$. The exponent of the running time depends on
$k_0$ and $1/\kappa$.
\end{proof}

With $k_0\ge2$ and $I=\{s,t\}$ for $s\ne t$, one part and both vertices
odd, this gives prize-collecting $s$--$t$ stroll, a walk from $s$ to
$t$. Singleton parts and an empty odd set give several tours with the
prescribed vertices as depots: each component is traversed from one of
its depots, and the other depots may stay put; conversely, the union of
such tours is feasible~\cite[Corollary~1.1 and Section~1.3]{stroll}.

\paragraph{Ordered visits.}
The same bound holds for prize-collecting ordered TSP with at most $k_0$
required vertices. We spell out the special case of multi-path TSP noted
by Alimi, M\"omke and Ruderer~\cite[Definition~1 and footnote~2]{amr}.
For required vertices $v_1,\dots,v_q$ in cyclic order, $1\le q\le k_0$,
prescribe the $q$ pairs $\{v_i,v_{i+1}\}$, where $v_{q+1}=v_1$; Li's
model allows pairs with shared endpoints, repeated pairs and coincident
ends~\cite[Appendix~A.1]{stroll}. Splitting an ordered tour at the
required vertices preserves its length and its set of visited vertices.
Conversely, orient the $i$-th walk from $v_i$ to $v_{i+1}$ and
concatenate the walks in order. Keep each required vertex at its
junction and one occurrence of every other visited vertex; shortcutting
the remaining occurrences respects the order, preserves the visited set
and does not increase the length. Thus the optima agree. For an
unrestricted number of required vertices, see~\cite{amr}.

\ifquotas
\section{Several toll-free passages}\label{sec:quota}

This extension of Section~\ref{sec:price} is independent of the
approximation results. Assume the setting of
Theorem~\ref{thm:pricing}, with free interiors, and give each region
$C$ an integer quota $h_C\ge1$. Let
\[
  \Phi_h(z)=\ell(z)+\sum_{C\in\mathcal L}\lambda_C[d_z(C)-2h_C]_+ ,
\]
so that the first $h_C$ passages through $C$ are toll-free. We
allow a smaller region to have a larger quota.

\begin{proposition}\label{prop:quota}
If $h_A\ge h_C$ for all regions $A\subseteq C$, then the conclusions of
Theorem~\ref{thm:pricing} and Proposition~\ref{prop:round} hold with
$\Phi_h$ in place of $\Phi$.
\end{proposition}
\begin{proof}
Replace two by $2h_C$ in the crossing bound for $C$
in~\eqref{eq:capacity}. In Proposition~\ref{prop:capacities} set
$b_X=2h_X$ at a block $X$. Pair its external ends arbitrarily and
connect each pair in $D[X]$. Each of the at most $h_X$ passages
crosses any region $A\subseteq X$ at most twice, giving at most
$2h_X\le2h_A$ crossings. This is the only use of monotonicity.
In the extremality argument choose $\theta>0$ small enough that
$(1-\theta)d_z(C)>2h_C$ whenever $\sigma_C>0$. The excess again
varies linearly along each segment.
The same encoding and~\eqref{eq:joinlp} with the new crossing bounds
give the algorithm.

For Proposition~\ref{prop:round}, first clip $z$ at one and cap the
quotas at $\max\{1,|E|\}$. This preserves monotonicity and changes
no cost on the unit box, which contains both the clipped input and
every forest incidence vector. Use rates $d_J(C)/2-h_C$ and initialize
$t_C=[d_z(C)/2-h_C]_+$. Return when all active rates are nonnegative.
Otherwise use the minimum of $t_C/(h_C-d_J(C)/2)$ over negative
rates as $\delta$. The proof applies with $t_C=d_{\tilde z}(C)/2-qh_C$ and
block bounds $d_{\tilde z}(X)\le2qh_X$. Every update multiplies a common
denominator by at most the cap, and the same bound on the growth of
the counters holds. The matching construction remains polynomial in size.
\end{proof}

\paragraph{A drop of one can already fail.}
Let $h_C>h_A\ge1$ be integers. Let $C=\{u,v\}$ and $A=\{u\}$, both with
toll one. Take terminals $a,b,c,d$, edges $au$, $bu$, $cv$, $dv$ and
$uv$ of length zero, and edges $ac$ and $bd$ of length two. Add $h_A$
pairs of new terminals as leaves at $u$, and $h_C-1-h_A$ pairs as leaves
at $v$, all on edges of length zero. Both regions have free interiors.
For a join $J$, write $k_J(S)=d_J(S)/2$ for its number of passages through $S$.

After cancelling pairs of copies of each edge, which cannot increase
the cost, let $j$ be the number of chosen edges among $ac$ and $bd$.
All leaf edges are forced. Each of $a,b,c,d$ uses its edge of
length zero exactly when no chosen edge covers it, and $uv$ is used
exactly when $j=1$. Thus
\[
\begin{array}{c|ccc}
 j &0&1&2\\ \hline
 k_J(C)-h_C &1&0&-1\\
 k_J(A)-h_A &1&1&0\\
 \text{length plus tolls}&4&4&4
\end{array}
\]
The average of the joins for $j=0$ and $j=2$ is a fractional $T$-join of
length two and total toll one. So the conclusion of
Theorem~\ref{thm:pricing} fails already for two nested regions whose
quotas differ by one in the wrong direction.
\fi

{\small
\bibliographystyle{alpha}
\bibliography{parity-refs}
}

\end{document}